\pdfoutput=1
\documentclass[12pt,reqno]{amsart}
\usepackage[a4paper,margin=28mm]{geometry}
\usepackage[T1]{fontenc}
\usepackage{lmodern,mathtools,amssymb,mathrsfs,booktabs,tabularx,microtype,needspace,placeins,xcolor}
\usepackage[hidelinks]{hyperref}
\AtBeginDocument{%
  \setlength{\abovedisplayskip}{6pt plus 2pt minus 2pt}%
  \setlength{\belowdisplayskip}{6pt plus 2pt minus 2pt}%
  \setlength{\abovedisplayshortskip}{2pt plus 2pt}%
  \setlength{\belowdisplayshortskip}{4pt plus 2pt minus 1pt}%
  \setlength{\jot}{4pt}%
  \setlength{\textfloatsep}{14pt plus 2pt minus 2pt}%
  \setlength{\intextsep}{12pt plus 2pt minus 2pt}%
}
\hypersetup{pdftitle={Optimal codes with rank locality from linearized interpolation},pdfsubject={Codes with rank locality and linearized interpolation},pdfkeywords={Rank metric, rank locality, Gabidulin codes, linearized polynomials, finite fields}}
\newtheorem{theorem}{Theorem}[section]
\newtheorem{proposition}[theorem]{Proposition}
\newtheorem{lemma}[theorem]{Lemma}
\newtheorem{corollary}[theorem]{Corollary}
\theoremstyle{definition}

\newtheorem{example}[theorem]{Example}

\title[Linearized interpolation for codes with rank locality]{Optimal codes with rank locality from linearized interpolation}
\author{Xiaofeng Chen}
	\address{Sun Yat-Sen University, School of Mathematics, Guangzhou, 510275, P. R. China}
	\email{chenxf228@mail2.sysu.edu.cn}

\date{}

\begin{document}

\begin{abstract}
We construct linear codes of length $n = \ell R \leqslant m$ over a prescribed finite field $\mathbb{F}_{q^{m}}$, with rank measured over $\mathbb{F}_{q}$, that attain the Singleton-like bound for $(r, R - r + 1)$-rank locality on $\ell$ disjoint repair groups of size $R$, without assuming $R \mid m$. Fix $0 \leqslant t < \ell$, $1 \leqslant r < R$, and $n$ evaluation points linearly independent over $\mathbb{F}_{q}$. Inside the Gabidulin code of dimension $tR + r$, there is at most one subcode of dimension $(t + 1)r$ whose restriction to each group has dimension at most $r$. We show that such a subcode exists if and only if $t + 1$ explicit subspace polynomials restrict to proportional maps on every group. This criterion does not depend on $r$. Whenever it holds, truncating top coefficients produces optimal codes of dimension $tr + u$ and duality produces optimal codes of dimension $(\ell - 1 - t)r + u$ for all $1 \leqslant u \leqslant r$.

We give deterministic evaluation points realizing every dimension $1 \leqslant k \leqslant \ell r$ whenever $\ell \leqslant q^{\gcd(m, R)} + 1$, and use polynomial congruences to obtain more groups at low layers. For the residue construction we prove $\ell \leqslant q^{R - r} + t - 1$ for $t \geqslant 2$. When $R$ is a power of $\operatorname{char}\mathbb{F}_{q}$ and $R^{2} - 1 \mid m$, a semilinear operator yields optimal codes at all dimensions for $\ell \leqslant R - 1$, including families with $\gcd(m, R) = 1$. For $k=tr+u$, put $e=t$ if $u=r$ and $e=t-1$ otherwise. For $e\geqslant 2$, the codes obtained with $P(Z)=Z^R+Z-1$ and $s=R-1$ are semilinearly rank-inequivalent to scalar-power constructions if $\ell > e + 2q$ (or $\ell \geqslant e + 4$ over $\mathbb{F}_{2}$). This gives, in particular, a binary $[56, 16, 29]$ code over $\mathbb{F}_{2^{63}}$. Finally, we construct codes whose global minimum rank distance is only $R - r + 1$ even though every shortening on $t$ repair groups is a Gabidulin code.
\end{abstract}

\maketitle
\raggedbottom

\section{Introduction}\label{sec:intro}

In \cite[Example~2]{kadhe}, Kadhe et al. construct an optimal $[9, 4, 5]$ code over $\mathbb{F}_{2^{9}}$ with $(2, 2)$-rank locality by multiplying an $\mathbb{F}_{2}$-basis of $\mathbb{F}_{8}$ by three scalars to obtain three repair groups of size $3$. Over $\mathbb{F}_{2^{11}}$, the extension degree is larger, yet $\mathbb{F}_{8}$ is no longer a subfield and that construction does not apply.

We can still build optimal codes of length $9$ and $(2, 2)$-rank locality over $\mathbb{F}_{2^{11}}$ at dimensions $k = 4$ and $k = 3$, with minimum rank distances $5$ and $6$. Pick $\theta \in \mathbb{F}_{2^{11}}$ of degree $11$ over $\mathbb{F}_{2}$ and set $V = \operatorname{span}_{\mathbb{F}_{2}}\{1, \theta, \theta^{2}\}$. As evaluation points, take $\mathbb{F}_{2}$-bases of
\begin{equation}\label{eq:intro-u}
 U_{1} = \frac{V}{\theta^{3}}, \qquad U_{2} = \frac{V}{\theta^{3} - 1}, \qquad U_{3} = V.
\end{equation}
Any $\mathbb{F}_{2}$-linear relation among elements of \eqref{eq:intro-u} clears denominators to
\begin{equation}\label{eq:intro-rel}
 f(Z)(Z^{3} - 1) + g(Z)Z^{3} + h(Z)Z^{3}(Z^{3} - 1) = 0
\end{equation}
at $Z = \theta$, with $f, g, h \in \mathbb{F}_{2}[Z]$ of degree at most $2$. The left-hand side of \eqref{eq:intro-rel} has degree at most $8 < 11$, so it is the zero polynomial in $\mathbb{F}_{2}[Z]$. Reducing modulo $Z^{3}$ gives $f = 0$, and reducing modulo $Z^{3} - 1$ gives $g = 0$. It follows that $h = 0$ as well, so the sum of the spaces in \eqref{eq:intro-u} is direct.

Now let $L(X) = \prod_{v \in V}(X - v)$ be the $2$-linearized subspace polynomial of $V$, and define $B(X) = L(\theta^{3}X)$. Consider the $5$-dimensional space of $2$-linearized polynomials over $\mathbb{F}_{2^{11}}$ of ordinary degree at most $16$. Evaluation on a basis of $U_{3}$ imposes $3$ independent Moore conditions, so $L$ and $L^{2}$ span the kernel of restriction to $U_{3}$. In the same way, $B$ and $B^{2}$ span the kernel of restriction to $U_{1}$. For $x \in U_{2}$, additivity gives $B(x) - L(x) = L((\theta^{3} - 1)x) = 0$. We therefore have
\begin{equation}\label{eq:intro-res}
 B|_{U_{1}} = 0, \qquad B|_{U_{2}} = L|_{U_{2}}, \qquad L|_{U_{3}} = 0.
\end{equation}
Since $\ker L = U_{3}$ and $\ker B = U_{1}$, every nonzero map in \eqref{eq:intro-res} is injective. Evaluating $L, B, L^{2}, B^{2}$ on each group yields a $[3, 2, 2]$ Gabidulin code. Restricting a linear relation among these four evaluation rows to $U_{1}$ and then to $U_{3}$ proves that they are linearly independent. Each nonzero polynomial in their span has at most $16$ roots, so its binary kernel has dimension at most $4$. The resulting $[9, 4]$ code has minimum rank distance at least $9 - 4 = 5$, matching the bound of~\cite{kadhe}.

To raise the distance to $6$ at dimension $3$, cancel the $X^{16}$-term using the leading terms $X^{8}$ of $L$ and $\theta^{24}X^{8}$ of $B$. This leaves the three polynomials
\begin{equation}\label{eq:intro-dim3}
 L, \qquad B, \qquad B^{2} - \theta^{48}L^{2}.
\end{equation}
Every nonzero combination of \eqref{eq:intro-dim3} has ordinary degree at most $8$ and binary kernel dimension at most $3$, so the minimum rank distance is at least $6$. By \eqref{eq:intro-res}, the third polynomial in \eqref{eq:intro-dim3} restricts on the three groups to
\begin{equation}\label{eq:intro-dim3-res}
 -\theta^{48}L^{2}|_{U_{1}}, \qquad (1 - \theta^{48})L^{2}|_{U_{2}}, \qquad B^{2}|_{U_{3}}.
\end{equation}
In characteristic $2$, $\theta^{48} = 1$ would imply $\theta^{3} = 1$, which is false. Every local code from \eqref{eq:intro-dim3-res} still has dimension $2$; Example~\ref{ex:three-groups} lists the generator matrix.

In general, let $n = \ell R \leqslant m$ and let $\mathcal{C} \subseteq \mathbb{F}_{q^{m}}^{n}$ be an $\mathbb{F}_{q^{m}}$-linear code of dimension $k$ on $\ell$ disjoint repair groups of size $R$. For $1 \leqslant r < R$, $\mathcal{C}$ has $(r, R - r + 1)$-rank locality if every nonzero local codeword has rank weight at least $R - r + 1$ over $\mathbb{F}_{q}$. Write $k = tr + u$ with $0 \leqslant t < \ell$ and $1 \leqslant u \leqslant r$. The Singleton-like bound of Kadhe et al.~\cite{kadhe} is
\begin{equation}\label{eq:intro-bound}
 d_{R}(\mathcal{C}) \leqslant d := n - tR - u + 1.
\end{equation}
Junjie Huang proposed a probabilistic interpolation approach to attaining \eqref{eq:intro-bound}. In this paper we determine which evaluation point sets in $\mathbb{F}_{q^{m}}$ admit such codes and construct those points deterministically.

Fix $\ell$ groups of $R$ points in $\mathbb{F}_{q^{m}}$ that are jointly linearly independent over $\mathbb{F}_{q}$. At $u = r$, the Gabidulin code of dimension $tR + r$ already has minimum rank distance $d$ in \eqref{eq:intro-bound}, and Theorem~\ref{thm:criterion} shows that it contains at most one subcode of dimension $(t + 1)r$ with local dimensions at most $r$. Forming the $t + 1$ monic subspace polynomials that each vanish on $t$ of the first $t + 1$ groups, this subcode exists if and only if those $t + 1$ polynomials restrict to proportional maps on every remaining group (as $L$ and $\theta^{-24}B$ do on $U_{2}$ in \eqref{eq:intro-res}). That rank-one test depends only on $t$ and the evaluation points. Applied at local dimension $r$, eliminating the $r - u$ highest coefficients gives optimal codes of dimension $tr + u$. Applied at local dimension $R - r$, duality gives optimal codes of dimension $(\ell - 1 - t)r + u$ by Theorem~\ref{thm:duality}.

\subsection{Related work}

For Gabidulin codes~\cite{gab}, the distance bound comes from the root bound for linearized polynomials. In \cite[Construction~1]{kadhe}, group $v$ is an $\mathbb{F}_{q}$-basis of $\beta_{v}\mathbb{F}_{q^{R}}$. Writing $x^{[i]} = x^{q^{i}}$, every $b \in \mathbb{F}_{q^{R}}$ satisfies
\begin{equation}\label{eq:intro-kadhe}
 (\beta_{v} b)^{[jR + h]} = \beta_{v}^{[jR + h]}b^{[h]}.
\end{equation}
In \eqref{eq:intro-kadhe}, increasing $j$ scales a fixed local row by $\beta_{v}^{[jR + h]}$ and the exponent $jR + h$ controls the global degree. The conditions $R \mid n$, $n \mid m$, and $r \mid k$ of~\cite{kadhe} can be relaxed to $R \mid m$ for $n = \ell R \leqslant m$, and keeping $u$ rows in layer $t$ handles $r \nmid k$ (Theorem~\ref{thm:subfield}). Throughout, rank locality is defined on a fixed coordinate partition; see Garnier, Lavauzelle, Nardi, and Zappatore~\cite{glnz} for recovery on subspaces of the domain of a matrix code.

When $R \nmid m$, we replace scaled copies of $\mathbb{F}_{q^{R}}$ by spaces of fractions as in \eqref{eq:intro-u}. Clearing pairwise coprime denominators establishes $\mathbb{F}_{q}$-independence, and reduction modulo each denominator controls the local projections. Pratihar and Randrianarisoa~\cite{pr} construct rank-metric codes from automorphisms of rational function fields and then specialize to finite fields. Here the fractions specify evaluation points directly in $\mathbb{F}_{q^{m}}$.

Bastioni, Darwish, and Micheli~\cite[Theorem~3.1]{bdm} use the $(T - a_{v})$-torsion spaces of a rank-$R$ Drinfeld module for distinct $a_{v} \in \mathbb{F}_{q}^{\times}$, assuming the combined torsion splits in $\mathbb{F}_{q^{m}}$. On group $v$, $\phi_{T}^{j}$ acts as multiplication by $a_{v}^{j}$. In Section~\ref{sec:semi}, we take $a_{v}U$ for independent scalars $a_{v}$ in an intermediate subfield and the fixed space $U$ of a semilinear operator $T$, so $T^{j}$ acts on group $v$ as multiplication by $a_{v}^{[jR]}/a_{v}$. Theorem~\ref{thm:separate} proves that these codes are semilinearly rank-inequivalent to the scalar-power family \eqref{eq:ordinary}. For $q = 2$ and $m = R^{2} - 1$, the trinomial defining $U$ belongs to the family of Santonastaso and Zullo~\cite[Section~5]{sz} (see also~\cite{ep} for related linearized polynomials with large kernels), and Lemma~\ref{lem:fixed} establishes the subfield-independence needed to place multiple scaled copies of $U$ into disjoint repair groups.

\section{Preliminaries and coefficient specialization}\label{sec:prelim}

Let $q$ be a prime power and $m \geqslant 1$ an integer. All codes in this paper are linear over $\mathbb{F}_{q^{m}}$ with rank measured over $\mathbb{F}_{q}$. For $c = (c_{1}, \ldots, c_{N}) \in \mathbb{F}_{q^{m}}^{N}$, its \emph{rank weight} is
\[
 \operatorname{wt}_{R}(c) = \dim_{\mathbb{F}_{q}}\operatorname{span}_{\mathbb{F}_{q}}\{c_{1}, \ldots, c_{N}\},
\]
and the minimum rank distance $d_{R}(\mathcal{C})$ of a nonzero code $\mathcal{C} \subseteq \mathbb{F}_{q^{m}}^{N}$ is the least rank weight of a nonzero codeword. Prescribing zeros in $\dim_{\mathbb{F}_{q^{m}}}\mathcal{C} - 1$ coordinates yields the Singleton bound
\begin{equation}\label{eq:singleton}
 d_{R}(\mathcal{C}) \leqslant N - \dim_{\mathbb{F}_{q^{m}}}\mathcal{C} + 1.
\end{equation}
For $N \leqslant m$, codes attaining \eqref{eq:singleton} are \emph{maximum rank distance} (MRD) codes.

Let $\mathcal{C} \subseteq \mathbb{F}_{q^{m}}^{n}$ have length $n = \ell R \leqslant m$ and dimension $k$, with coordinates partitioned into $\ell$ disjoint repair groups $\Gamma_{1}, \ldots, \Gamma_{\ell}$ of size $R$. For $1 \leqslant r < R$, set $\delta = R - r + 1$. We say that $\mathcal{C}$ has \emph{$(r, \delta)$-rank locality} if every nonzero word in each punctured local code $\mathcal{C}|_{\Gamma_{v}}$ has rank weight at least $\delta$. A local word vanishing on $r$ positions has rank at most $R - r < \delta$ and must be zero. Consequently,
\begin{equation}\label{eq:loc-dim-cap}
 \dim_{\mathbb{F}_{q^{m}}}\bigl(\mathcal{C}|_{\Gamma_{v}}\bigr) \leqslant r \qquad (1 \leqslant v \leqslant \ell),
 \qquad k \leqslant \ell r.
\end{equation}
Write $k = tr + u$ with $0 \leqslant t < \ell$ and $1 \leqslant u \leqslant r$. By \eqref{eq:loc-dim-cap}, setting $t$ complete repair groups and $u - 1$ further coordinates to zero imposes at most $k - 1$ linear conditions. Any nonzero word satisfying them has rank weight at most $n - tR - u + 1$. This gives the Singleton-like bound $d_{R}(\mathcal{C}) \leqslant d$ of Kadhe et al.~\cite{kadhe}, where
\begin{equation}\label{eq:target}
 d = n - tR - u + 1.
\end{equation}
We call $\mathcal{C}$ \emph{optimal} if $d_{R}(\mathcal{C}) = d$. Every local projection of an optimal code is an $[R, \min(k, r), R - \min(k, r) + 1]$ MRD code. When $k > r$, we have $t \geqslant 1$. If some local code had dimension at most $r - 1$, placing its group among the $t$ zero groups would impose at most $tr - 1$ conditions and leave room for $u$ further zeros, producing a nonzero word of rank at most $d - 1$. When $k \leqslant r$, we have $d = n - k + 1$. Deleting the $n - R$ coordinates outside a group lowers rank by at most $n - R$, so projection onto each group is injective and attains \eqref{eq:singleton}.

Let $\sigma(x) = x^{q}$ be the Frobenius automorphism of $\mathbb{F}_{q^{m}}/\mathbb{F}_{q}$. Write $x^{[h]} = \sigma^{h}(x)$ for $h \in \mathbb{Z}$, applied entrywise to vectors and matrices, and $f^{[h]}(X) = f(X)^{q^{h}}$ for $h \geqslant 0$. Denote by
\begin{equation}\label{eq:ld-space}
 \mathcal{L}_{D} = \Bigl\{\sum_{i = 0}^{D} f_{i}X^{[i]} : f_{0}, \ldots, f_{D} \in \mathbb{F}_{q^{m}}\Bigr\}
\end{equation}
the $\mathbb{F}_{q^{m}}$-space of $q$-linearized polynomials of $q$-degree at most $D$. Given an $\mathbb{F}_{q}$-basis $x_{1}, \ldots, x_{n}$ of an $n$-dimensional subspace $V \subseteq \mathbb{F}_{q^{m}}$, define $\operatorname{ev}(f) = (f(x_{1}), \ldots, f(x_{n}))$. Since $f \in \mathcal{L}_{D}$ in \eqref{eq:ld-space} is $\mathbb{F}_{q}$-linear, the entries of $\operatorname{ev}(f)$ span $f(V)$, so
\begin{equation}\label{eq:ev-rank}
 \operatorname{wt}_{R}(\operatorname{ev}(f)) = \dim_{\mathbb{F}_{q}} f(V) = n - \dim_{\mathbb{F}_{q}}(V \cap \ker f).
\end{equation}
A nonzero $f \in \mathcal{L}_{D}$ has at most $q^{D}$ roots. For $D < n$, evaluation is injective and \eqref{eq:ev-rank} gives $\operatorname{wt}_{R}(\operatorname{ev}(f)) \geqslant n - D$. Taking $D = b - 1$ gives the $[n, b, n - b + 1]$ Gabidulin code~\cite{gab}, generated by the first $b$ Moore rows $(x_{1}^{[i]}, \ldots, x_{n}^{[i]})$ ($0 \leqslant i < b$). Applying a common Frobenius shift shows that any $b$ consecutive Moore rows are linearly independent for $b \leqslant n$.

For any $\mathbb{F}_{q}$-subspace $U \subseteq \mathbb{F}_{q^{m}}$, let $A_{U}$ denote the unique monic linearized polynomial of $q$-degree $\dim_{\mathbb{F}_{q}} U$ with root space $U$. Starting from $A_{\{0\}} = X$, we compute $A_{U}$ one basis vector at a time: if $A = A_{U}$ and $z \notin U$, then
\begin{equation}\label{eq:subspace-rec}
 A_{U + \mathbb{F}_{q}z} = A^{[1]} - A(z)^{q - 1}A.
\end{equation}
The right-hand side of \eqref{eq:subspace-rec} is monic of $q$-degree $\dim_{\mathbb{F}_{q}} U + 1$ and vanishes on $U + \mathbb{F}_{q}z$, so the root bound confirms both that $U + \mathbb{F}_{q}z$ is its exact root space and that $A_{U + \mathbb{F}_{q}z}$ is unique.

\subsection{Two tests for minimum distance}

Changing the field of definition requires testing minimum rank distance on both generator matrices and parity-check matrices.

\begin{lemma}\label{lem:rank-tests}
Let $1 \leqslant d \leqslant N$ and set $s = N - d + 1$.
\begin{enumerate}
\item A matrix $G \in \mathbb{F}_{q^{m}}^{b\times N}$ generates a code of dimension $b$ and minimum rank distance at least $d$ if and only if $\operatorname{rank}_{\mathbb{F}_{q^{m}}}(GA) = b$ for every rank-$s$ matrix $A \in \mathbb{F}_{q}^{N\times s}$.
\item The kernel $\{c \in \mathbb{F}_{q^{m}}^{N} : Hc^{\top} = 0\}$ contains no nonzero word of rank weight less than $d$ if and only if $\operatorname{rank}_{\mathbb{F}_{q^{m}}}(HB) = d - 1$ for every rank-$(d - 1)$ matrix $B \in \mathbb{F}_{q}^{N\times(d - 1)}$.
\end{enumerate}
\end{lemma}

\begin{proof}
For $c \in \mathbb{F}_{q^{m}}^{N}$, the map $v \mapsto cv$ on $\mathbb{F}_{q}^{N}$ has image equal to the $\mathbb{F}_{q}$-span of the entries of $c$. We have $\operatorname{wt}_{R}(c) \leqslant d - 1$ if and only if its kernel has $\mathbb{F}_{q}$-dimension at least $s = N - d + 1$. Taking $s$ independent kernel vectors as columns of $A \in \mathbb{F}_{q}^{N\times s}$, this means
\begin{equation}\label{eq:rank-test-ca}
 cA = 0 \qquad \text{for some rank-}s\text{ matrix } A \in \mathbb{F}_{q}^{N\times s}.
\end{equation}
Substituting $c = zG$ into \eqref{eq:rank-test-ca} shows that a nonzero $z \in \mathbb{F}_{q^{m}}^{b}$ yields $zGA = 0$ precisely when the first rank condition fails. In particular, full rank of $GA$ also prevents a nonzero message from encoding to zero.

For the second assertion, let the columns of $B \in \mathbb{F}_{q}^{N\times(d - 1)}$ form an $\mathbb{F}_{q}$-basis of $\ker A^{\top}$. Since rank is unchanged by scalar extension, $cA = 0$ holds if and only if $c^{\top} = Bz$ for some $z \in \mathbb{F}_{q^{m}}^{d - 1}$, and every rank-$(d - 1)$ matrix $B$ arises this way by taking the columns of $A$ to be a basis of $\ker B^{\top}$. As $Bz \neq 0$ whenever $z \neq 0$, the equation $Hc^{\top} = HBz = 0$ is equivalent to failure of the second rank condition.
\end{proof}

In particular, if $1 \leqslant w < N$ and a parity-check row space contains $v, v^{[1]}, \ldots, v^{[w - 1]}$ on $N$ $\mathbb{F}_{q}$-independent entries of $v$, then for every rank-$w$ matrix $B \in \mathbb{F}_{q}^{N\times w}$ the entries of $vB$ remain $\mathbb{F}_{q}$-independent and $v^{[i]}B = (vB)^{[i]}$ forms a nonsingular $w\times w$ Moore matrix, so Lemma~\ref{lem:rank-tests} gives minimum rank distance at least $w + 1$.

\subsection{Construction from a subfield}\label{subsec:subfield}

\Needspace{10\baselineskip}
\begin{theorem}\label{thm:subfield}
Suppose $R \mid m$ and set $S = \mathbb{F}_{q^{R}} \subset \mathbb{F}_{q^{m}}$. Choose an $\mathbb{F}_{q}$-basis $a_{1}, \ldots, a_{R}$ of $S$ and $\ell$ elements $\beta_{1}, \ldots, \beta_{\ell} \in \mathbb{F}_{q^{m}}$ linearly independent over $S$, and define $x_{v, i} = \beta_{v} a_{i}$. Index the rows by
\begin{equation}\label{eq:subfield-exps}
 \mathcal{E} = \{jR + h : 0 \leqslant j < t, \ 0 \leqslant h < r\} \cup \{tR + h : 0 \leqslant h < u\}.
\end{equation}
Then $G_{e, (v, i)} = x_{v, i}^{[e]}$ ($e \in \mathcal{E}$) generates an $[n, k]_{\mathbb{F}_{q^{m}}}$ code with local rank distance $R - \min(k, r) + 1$ and global rank distance $d$.
\end{theorem}

\begin{proof}
Group any $\mathbb{F}_{q}$-linear relation among the $x_{v, i}$ by index $v$ to get an $S$-linear relation among $\beta_{1}, \ldots, \beta_{\ell}$. Every $S$-coefficient vanishes, and $\mathbb{F}_{q}$-independence of $a_{1}, \ldots, a_{R}$ forces every $\mathbb{F}_{q}$-coefficient to vanish. A nonzero message $(c_{e})_{e \in \mathcal{E}}$ defines a nonzero polynomial $P(X) = \sum_{e \in \mathcal{E}} c_{e}X^{[e]} \in \mathcal{L}_{tR + u - 1}$ by \eqref{eq:subfield-exps}, so \eqref{eq:ev-rank} proves dimension $k$ and global distance at least $n - tR - u + 1$. On group $v$, since $a_{i} \in S$,
\begin{equation}\label{eq:subfield-local}
 (\beta_{v} a_{i})^{[jR + h]} = \beta_{v}^{[jR + h]}a_{i}^{[h]}.
\end{equation}
By \eqref{eq:subfield-local}, the local row space is spanned by $(a_{i}^{[h]})_{i}$ for $0 \leqslant h < \min(k, r)$, which generates a Gabidulin code of distance $R - \min(k, r) + 1$. Equality globally follows from \eqref{eq:target}.
\end{proof}

When $\mathbb{F}_{q^{m}} = \mathbb{F}_{q}(\theta)$, we have $[S(\theta):S] = m/R \geqslant \ell$, so $\beta_{v} = \theta^{v - 1}$ works and an $\mathbb{F}_{q}$-basis of $S$ is found from the $\mathbb{F}_{q}$-linear system $a^{[R]} - a = 0$. Fixing basis and pivot orders makes every choice deterministic.

\subsection{Specialization to a prescribed extension}\label{subsec:specialization}

Since $R \mid n$, Theorem~\ref{thm:subfield} always yields an optimal code over $K_{0} = \mathbb{F}_{q^{n}}$. When $n \nmid m$, there is no embedding of $K_{0}$ into $\mathbb{F}_{q^{m}}$. Set $g = \gcd(n, m)$, $E = \mathbb{F}_{q^{g}}$, $a = n/g$, and $h = m/g$, and choose generators $\xi$ of $K_{0}/E$ and $\eta$ of $\mathbb{F}_{q^{m}}/E$. Express each $c \in K_{0}$ uniquely as $c = p_{c}(\xi)$ with $p_{c} \in E[Y]$ of degree less than $a$. For any matrix $P$ over $K_{0}$, let $\widetilde{P}(Y)$ denote the lifted matrix over $E[Y]$ obtained by replacing each entry $c$ with $p_{c}(Y)$.

\begin{lemma}\label{lem:specialize}
Let $M(Y)$ be a square matrix over $E[Y]$ with $\det M(\xi) \neq 0$. If $\deg \det M(Y) < h$, then $\det M(\eta) \neq 0$.
\end{lemma}

\begin{proof}
The determinant $\det M(Y)$ is a nonzero polynomial in $E[Y]$ whose degree is strictly below the degree $h$ of the minimal polynomial of $\eta$ over $E$, so it cannot vanish at $\eta$.
\end{proof}

\Needspace{10\baselineskip}
\begin{theorem}\label{thm:transfer}
Put $w = d - 1$. Given field presentations over $E$, an optimal $[n, k, d]_{\mathbb{F}_{q^{m}}}$ code with $(r, \delta)$-rank locality can be constructed deterministically whenever
\begin{equation}\label{eq:transfer}
 m > (n - g)\min(2k, w).
\end{equation}
\end{theorem}

\begin{proof}
If $k \leqslant r$, the first $k$ Moore rows on $n$ $\mathbb{F}_{q}$-independent points of $\mathbb{F}_{q^{m}}$ already meet \eqref{eq:target}. Assume $k > r$ and let $G_{0}$ be the generator matrix over $K_{0}$ from Theorem~\ref{thm:subfield}. We specialize either a factored generator matrix or a parity-check matrix depending on which term attains the minimum in \eqref{eq:transfer}.

First consider the generator branch. On each group $\Gamma_{v}$, pick a row basis $D_{v} \in K_{0}^{r\times R}$ of $G_{0}|_{\Gamma_{v}}$ and solve $G_{0}|_{\Gamma_{v}} = P_{v}D_{v}$ for $P_{v} \in K_{0}^{k\times r}$. Set $P = (P_{1} \mid \cdots \mid P_{\ell})$ and $D = \operatorname{diag}(D_{1}, \ldots, D_{\ell})$, and define
\begin{equation}\label{eq:specialized-generator}
 G = \widetilde{P}(\eta)\,\widetilde{D}(\eta).
\end{equation}
Take any rank-$(n - d + 1)$ matrix $A \in \mathbb{F}_{q}^{n\times(n - d + 1)}$. By Lemma~\ref{lem:rank-tests}, some $k\times k$ submatrix $M_{A}(Y)$ of $\widetilde{P}(Y)\widetilde{D}(Y)A$ satisfies $\det M_{A}(\xi) \neq 0$. Every entry of $\widetilde{P}(Y)\widetilde{D}(Y)$ has degree at most $2(a - 1)$, so
\begin{equation}\label{eq:gen-deg}
 \deg \det M_{A}(Y) \leqslant 2k(a - 1).
\end{equation}
If $h > 2k(a - 1)$, Lemma~\ref{lem:specialize} and \eqref{eq:gen-deg} give $\det M_{A}(\eta) \neq 0$ for every $A$. Thus $G$ in \eqref{eq:specialized-generator} has dimension $k$ and distance at least $d$. On group $v$, any rank-$r$ matrix $B \in \mathbb{F}_{q}^{R\times r}$ satisfies $\det(\widetilde{D}_{v}(\xi)B) \neq 0$ and
\begin{equation}\label{eq:loc-deg}
 \deg \det\bigl(\widetilde{D}_{v}(Y)B\bigr) \leqslant r(a - 1) \leqslant 2k(a - 1) < h.
\end{equation}
By Lemma~\ref{lem:specialize} and \eqref{eq:loc-deg}, $\widetilde{D}_{v}(\eta)$ generates an $[R, r, \delta]$ MRD code that contains the $v$-th local code of \eqref{eq:specialized-generator}.

Next consider the parity-check branch. Pick $\delta - 1$ independent local parity checks on each group of $G_{0}$ and pad them with zeros outside that group. Extend these rows to a basis $H_{0} \in K_{0}^{(n - k)\times n}$ of the dual code, and set
\begin{equation}\label{eq:specialized-check}
 H = \widetilde{H}_{0}(\eta).
\end{equation}
For any rank-$w$ matrix $B \in \mathbb{F}_{q}^{n\times w}$, Lemma~\ref{lem:rank-tests} gives a $w\times w$ submatrix $N_{B}(Y)$ of $\widetilde{H}_{0}(Y)B$ with $\det N_{B}(\xi) \neq 0$ and
\begin{equation}\label{eq:chk-deg}
 \deg \det N_{B}(Y) \leqslant w(a - 1).
\end{equation}
When $h > w(a - 1)$, Lemma~\ref{lem:specialize} and \eqref{eq:chk-deg} preserve this minor at $\eta$, so $\ker H$ in \eqref{eq:specialized-check} has distance at least $d$. Since the padded local rows keep their zero blocks and $\delta - 1 \leqslant w$, the same bound gives local distance at least $\delta$. Counting rows of $H$ and applying \eqref{eq:loc-dim-cap} yields
\begin{equation}\label{eq:ker-dim}
 k \leqslant \dim_{\mathbb{F}_{q^{m}}}\ker H \leqslant \ell r.
\end{equation}
On the interval \eqref{eq:ker-dim}, the bound \eqref{eq:target} decreases strictly with dimension. Hence $\dim_{\mathbb{F}_{q^{m}}}\ker H = k$ and the distance is $d$. Using \eqref{eq:specialized-generator} when $2k \leqslant w$ and \eqref{eq:specialized-check} otherwise requires only $h > (a - 1)\min(2k, w)$, which is \eqref{eq:transfer}.
\end{proof}

With fixed bases and pivot orders, every step in Theorem~\ref{thm:transfer} is deterministic. Finding bases of $S \subseteq K_{0}$ and choosing $\beta_{v}$ over $S$ take $O(n^{3})$ operations over $\mathbb{F}_{q}$ (plus polynomial cost for Frobenius matrices). Block factorization and dual-basis computation take $O(n^{3})$ operations in the respective fields, and evaluating $O(n^{2})$ polynomials of degree below $n/g$ at $\eta$ runs by Horner's rule. Taking $E = \mathbb{F}_{q}$ gives the weaker condition $m > (n - 1)\min(2k, w)$ in ordinary polynomial bases.

\subsection{The smallest and largest dimensions}

\begin{proposition}\label{prop:end-dimensions}
For every $m \geqslant n$, deterministic optimal codes over $\mathbb{F}_{q^{m}}$ exist whenever $k \leqslant r$ or $(\ell - 1)r < k \leqslant \ell r$.
\end{proposition}

\begin{proof}
Let $\mathbb{F}_{q^{m}} = \mathbb{F}_{q}(\theta)$ and split $1, \theta, \ldots, \theta^{n - 1}$ into $\ell$ consecutive blocks $\boldsymbol{x}_{1}, \ldots, \boldsymbol{x}_{\ell}$, setting $\boldsymbol{x} = (\boldsymbol{x}_{1}, \ldots, \boldsymbol{x}_{\ell})$. For $k \leqslant r$, the first $k$ Moore rows on $\boldsymbol{x}$ generate a Gabidulin code of global distance $n - k + 1$ and local distance $R - k + 1$.

For $k = (\ell - 1)r + u$ ($1 \leqslant u \leqslant r$), \eqref{eq:target} gives $d = R - u + 1$. Impose the $n - k = \ell(R - r) + r - u$ parity-check rows
\begin{equation}\label{eq:end-checks}
 \begin{array}{ll}
 \boldsymbol{r}_{v, h} = (0, \ldots, 0, \boldsymbol{x}_{v}^{[h]}, 0, \ldots, 0)
 & (1 \leqslant v \leqslant \ell, \quad 0 \leqslant h < R - r), \\[2pt]
 \boldsymbol{x}^{[h]} & (R - r \leqslant h < R - u),
 \end{array}
\end{equation}
where $\boldsymbol{x}_{v}^{[h]}$ occupies group $v$. Summing $\boldsymbol{r}_{v, h}$ over $v = 1, \ldots, \ell$ produces $\boldsymbol{x}^{[h]}$ for every $0 \leqslant h < R - r$. The row space of \eqref{eq:end-checks} therefore contains the first $R - u$ Moore rows on $\boldsymbol{x}$. By Lemma~\ref{lem:rank-tests}, the code has global distance at least $R - u + 1$ and local distance at least $R - r + 1$. Now restrict any linear relation among the rows of \eqref{eq:end-checks} to group $1$. This gives a relation among $R - u$ independent Moore rows, so every coefficient on $\boldsymbol{x}^{[h]}$ ($R - r \leqslant h < R - u$) vanishes. Disjointness of the groups and local Moore independence then force the remaining coefficients to vanish. Hence the kernel has dimension $k$ and meets \eqref{eq:target}.
\end{proof}

Proposition~\ref{prop:end-dimensions} covers every dimension when $\ell = 2$. For $\ell \geqslant 3$ and $R \nmid m$, intermediate dimensions at small $m - n$ remain open under \eqref{eq:transfer}, which can grow quadratically in $n$ when $\gcd(n, m) = 1$ and both $k$ and $d - 1$ are linear in $n$.

\section{Subcodes of a Gabidulin code on fixed evaluation points}\label{sec:criterion}

Fix $n = \ell R$ evaluation points in $\mathbb{F}_{q^{m}}$ linearly independent over $\mathbb{F}_{q}$ and put $k = (t + 1)r$. The Gabidulin code of dimension $tR + r$ already has minimum rank distance $n - tR - r + 1$, and shortening it on any $t$ groups leaves dimension $r$. In a subcode of dimension $(t + 1)r$ with local dimensions at most $r$, shortening on the same $t$ groups imposes at most $tr$ conditions. At least $r$ dimensions remain, so the two shortenings must coincide.

\subsection{A test using subspace polynomials}

\Needspace{10\baselineskip}
\begin{theorem}\label{thm:criterion}
Let $U_{1}, \ldots, U_{\ell}$ be $R$-dimensional $\mathbb{F}_{q}$-subspaces of $\mathbb{F}_{q^{m}}$ forming a direct sum, with ordered bases $\boldsymbol{x}_{v}$. Fix $0 \leqslant t < \ell$, and for $1 \leqslant i \leqslant t + 1$ define
\begin{equation}\label{eq:ai-def}
 A_{i} = A_{\;\bigoplus_{1 \leqslant j \leqslant t + 1, \ j \neq i} U_{j}}.
\end{equation}
The Gabidulin code $\operatorname{ev}(\mathcal{L}_{tR + r - 1})$ contains a subcode of dimension $(t + 1)r$ with local dimensions at most $r$ if and only if
\begin{equation}\label{eq:test}
 \operatorname{rank}_{\mathbb{F}_{q^{m}}}\bigl(A_{i}(\boldsymbol{x}_{v})\bigr)_{1 \leqslant i \leqslant t + 1} = 1
 \qquad (1 \leqslant v \leqslant \ell),
\end{equation}
where each matrix has $t + 1$ rows and $R$ columns. If \eqref{eq:test} holds, this subcode is unique and equals the evaluation of
\begin{equation}\label{eq:f-span}
 \mathcal{F} = \operatorname{span}_{\mathbb{F}_{q^{m}}}\{A_{i}^{[h]} : 1 \leqslant i \leqslant t + 1, \ 0 \leqslant h < r\}.
\end{equation}
For every $1 \leqslant u \leqslant r$, evaluating $\mathcal{F} \cap \mathcal{L}_{tR + u - 1}$ gives an optimal code of dimension $tr + u$. When $t \geqslant 1$, all these codes have the same $r$-dimensional restriction on each repair group.
\end{theorem}

\begin{proof}
Evaluation is injective on $\mathcal{L}_{tR + r - 1}$, so we work directly with polynomials. For $1 \leqslant i \leqslant t + 1$, let $S_{i} \subseteq \mathcal{L}_{tR + r - 1}$ consist of the polynomials vanishing on the $t$ groups $U_{j}$ ($1 \leqslant j \leqslant t + 1$, $j \neq i$). These $tR$ conditions are independent by Moore rank, so $\dim_{\mathbb{F}_{q^{m}}} S_{i} = r$. The $r$ shifts $A_{i}, A_{i}^{[1]}, \ldots, A_{i}^{[r - 1]}$ of \eqref{eq:ai-def} lie in $S_{i}$ and have distinct $q$-degrees. Hence
\begin{equation}\label{eq:si-span}
 S_{i} = \operatorname{span}_{\mathbb{F}_{q^{m}}}\{A_{i}, A_{i}^{[1]}, \ldots, A_{i}^{[r - 1]}\}.
\end{equation}
Restriction to $U_{i}$ is injective on $S_{i}$, since a nonzero kernel element would vanish on a subspace of dimension $(t + 1)R > tR + r - 1$. Every other $S_{j}$ ($j \neq i$) vanishes on $U_{i}$, so the spaces \eqref{eq:si-span} sum directly to $\mathcal{F}$ in \eqref{eq:f-span}.

Let $\mathcal{D} \subseteq \mathcal{L}_{tR + r - 1}$ have dimension $(t + 1)r$ and local dimensions at most $r$. Restricting $\mathcal{D}$ to the $t$ groups defining $S_{i}$ has rank at most $tr$, which gives
\begin{equation}\label{eq:d-cap-si}
 r = (t + 1)r - tr \leqslant \dim_{\mathbb{F}_{q^{m}}}(\mathcal{D} \cap S_{i}) \leqslant \dim_{\mathbb{F}_{q^{m}}} S_{i} = r.
\end{equation}
By \eqref{eq:d-cap-si}, $\mathcal{D}$ contains every $S_{i}$. Dimension count then gives $\mathcal{D} = \mathcal{F}$.

Fix a group $U_{v}$. By the direct-sum hypothesis, $\ker A_{i}$ either contains $U_{v}$ or meets it only at $0$. When $U_{v} \not\subseteq \ker A_{i}$, the entries of $z = A_{i}(\boldsymbol{x}_{v})$ are $\mathbb{F}_{q}$-independent and $S_{i}$ restricts to the $r$-dimensional Gabidulin code
\begin{equation}\label{eq:lr-def}
 L_{r}(z) = \operatorname{span}_{\mathbb{F}_{q^{m}}}\{z, z^{[1]}, \ldots, z^{[r - 1]}\}.
\end{equation}
At least one index $i$ gives a nonzero restriction on $U_{v}$. The projection of $\mathcal{F}$ onto $U_{v}$ has dimension at most $r$ if and only if all nonzero summands \eqref{eq:lr-def} coincide. Write $L_{j}(z)$ for the span of the first $j$ rows of \eqref{eq:lr-def}. Since $j + 1 \leqslant R$, the $j + 1$ consecutive shifts with indices $-1, 0, \ldots, j - 1$ are linearly independent over $\mathbb{F}_{q^{m}}$. Therefore
\begin{equation}\label{eq:lj-inter}
 L_{j}(z) \cap L_{j}(z)^{[-1]} = L_{j - 1}(z) \qquad (2 \leqslant j \leqslant r).
\end{equation}
Iterating \eqref{eq:lj-inter} $r - 1$ times determines the line $\mathbb{F}_{q^{m}} z$ uniquely from $L_{r}(z)$. Equality of all nonzero local summands is equivalent to proportionality of the nonzero rows $A_{i}(\boldsymbol{x}_{v})$. This proves \eqref{eq:test} and shows that each local code is MRD of distance $R - r + 1$.

For $u < r$, set the coefficients of $X^{[tR + u]}, \ldots, X^{[tR + r - 1]}$ to zero. These $r - u$ linear conditions on $\mathcal{F}$ are independent because their coefficient matrix on $A_{1}^{[u]}, \ldots, A_{1}^{[r - 1]}$ is unit triangular. For every $1 \leqslant u \leqslant r$, we obtain
\begin{equation}\label{eq:f-trunc-dim}
 \dim_{\mathbb{F}_{q^{m}}}\bigl(\mathcal{F} \cap \mathcal{L}_{tR + u - 1}\bigr) = tr + u.
\end{equation}
Combining \eqref{eq:f-trunc-dim} with \eqref{eq:ev-rank} and \eqref{eq:target} proves optimality. When $t \geqslant 1$, every local projection of an optimal code has full dimension $r$ and must equal $L_{r}(z)$. When $t = 0$, the space is $\mathcal{L}_{u - 1}$ and each local code has dimension $u$.
\end{proof}

\subsection{Computing a generator matrix}\label{subsec:algorithm}

Given bases $\boldsymbol{x}_{1}, \ldots, \boldsymbol{x}_{\ell}$ and integers $r, k$, we test \eqref{eq:test} and construct a generator matrix directly. Only groups $v > t + 1$ need testing, since on each of the first $t + 1$ groups \eqref{eq:test} has a single nonzero row.

\begin{enumerate}
\item Write $k = tr + u$ with $1 \leqslant u \leqslant r$, expand all $n$ points in an $\mathbb{F}_{q}$-basis of $\mathbb{F}_{q^{m}}$, and verify that the resulting $m\times n$ matrix has rank $n$.
\item Compute $A_{1}, \ldots, A_{t + 1}$ via \eqref{eq:subspace-rec} and evaluate them at all $n$ points. For each $v > t + 1$, we have $A_{1}(x_{v, 1}) \neq 0$; test
\begin{equation}\label{eq:alg-cross}
 A_{i}(x_{v, b})A_{1}(x_{v, 1}) = A_{i}(x_{v, 1})A_{1}(x_{v, b})
 \qquad (2 \leqslant i \leqslant t + 1, \ 2 \leqslant b \leqslant R),
\end{equation}
and return a nonzero $2\times 2$ minor if \eqref{eq:alg-cross} fails.
\item Compute $\operatorname{ev}(A_{i})^{[h]}$ and the polynomial coefficients of $A_{i}^{[h]}$ for $1 \leqslant i \leqslant t + 1$ and $0 \leqslant h < r$. Reserve $A_{1}^{[u]}, \ldots, A_{1}^{[r - 1]}$ as pivot rows. On each remaining row with current polynomial $f$, step through $j = r - 1, r - 2, \ldots, u$: let $c$ be the coefficient of $X^{[tR + j]}$ in $f$, and update
\begin{equation}\label{eq:alg-elim}
 f \text{ to } f - cA_{1}^{[j]} \qquad \text{and} \qquad
 \operatorname{ev}(f) \text{ to } \operatorname{ev}(f) - c\operatorname{ev}(A_{1})^{[j]}.
\end{equation}
Output the $k$ resulting evaluation rows.
\end{enumerate}

Each update \eqref{eq:alg-elim} cancels one top coefficient without altering higher degrees, and no elimination occurs when $u = r$. In the introductory example with initial groups $U_{1}, U_{3}$, we have $A_{1} = L$ and $A_{2} = \theta^{-24}B$; rescaling $A_{2}$ by $\theta^{24}$ before taking shifts reduces \eqref{eq:alg-elim} to $B^{2} - \theta^{48}L^{2}$. Failure of \eqref{eq:alg-cross} rules out the $(t + 1)r$-dimensional subcode of Theorem~\ref{thm:criterion} for every $1 \leqslant r < R$, though for $u < r$ the test is sufficient only.

Step~1 uses $O(mn^{2})$ operations over $\mathbb{F}_{q}$. Count one Frobenius application as a single operation in $\mathbb{F}_{q^{m}}$. Computing and evaluating each $A_{i}$ costs $O((tR + 1)^{2} + n(tR + 1))$, checking \eqref{eq:alg-cross} costs $O((t + 1)n)$, forming shifts costs $O((t + 1)rn)$, and \eqref{eq:alg-elim} performs at most $k(r - u)$ row updates of length $O(n)$. The total cost over $\mathbb{F}_{q^{m}}$ is
\[
 O\bigl((t + 1)n^{2} + k(r - u)n\bigr).
\]
In explicit constructions, it is often simpler to give an alternative basis of $\operatorname{span}_{\mathbb{F}_{q^{m}}}\{A_{1}, \allowbreak \ldots, A_{t + 1}\}$. Applying Theorem~\ref{thm:criterion} at $r = 1$ shows that any $t + 1$ independent polynomials in $\mathcal{L}_{tR}$ whose restrictions on each group lie on one injective line generate the same space \eqref{eq:f-span}. Any monic basis element of $q$-degree $tR$ can serve as $A_{1}$ in \eqref{eq:alg-elim}.

\subsection{Intersections with dual Gabidulin codes}\label{sec:dual}

When \eqref{eq:test} holds at layer $t$, combining local parity checks with Moore rows also produces optimal codes at complementary dimensions $(\ell - 1 - t)r + u$. Write $M_{j}$ for the span of the first $j$ Moore rows on the evaluation points ($M_{0} = 0$). Let $P$ be the direct sum of $\ell$ local $[R, r, R - r + 1]$ MRD codes, with orthogonal complements taken under the standard $\mathbb{F}_{q^{m}}$-bilinear dot product.

\begin{theorem}\label{thm:duality}
Let $0 \leqslant j \leqslant n$ and write $j = vR + w$ with $0 \leqslant w < R$. Then
\begin{equation}\label{eq:deficit}
 \begin{aligned}
 \dim_{\mathbb{F}_{q^{m}}}(P \cap M_{j}) & \leqslant vr + \min(w, r), \\
 \dim_{\mathbb{F}_{q^{m}}}(P^{\perp} \cap M_{j}^{\perp}) & \leqslant (\ell - v)(R - r) - \max(w - r, 0),
 \end{aligned}
\end{equation}
and the gaps between the two upper bounds and the corresponding dimensions are equal. Whenever \eqref{eq:test} holds at $t$, the same evaluation points yield optimal codes of local dimension at most $r$ for every $1 \leqslant u \leqslant r < R$ in both of the following families:
\begin{enumerate}
\item a code of dimension $tr + u$ contained in $M_{tR + u}$;
\item a code of dimension $(\ell - 1 - t)r + u$ contained in $M_{(t + 1)R - u}^{\perp}$.
\end{enumerate}
\end{theorem}

\begin{proof}
Project onto the first $j$ coordinates in the given group order. This map is injective on $M_{j}$ by Moore independence. On $P$, its image has dimension $vr + \min(w, r)$, since any $r$ coordinates form an information set in a local MRD code. Restricting to $P \cap M_{j}$ gives the first bound in \eqref{eq:deficit}. Taking orthogonal complements of $P + M_{j}$ gives
\begin{equation}\label{eq:dual-dim-id}
 \dim_{\mathbb{F}_{q^{m}}}(P^{\perp} \cap M_{j}^{\perp}) = \ell(R - r) - j + \dim_{\mathbb{F}_{q^{m}}}(P \cap M_{j}).
\end{equation}
The two right-hand sides in \eqref{eq:deficit} differ by $\ell(R - r) - j$ as well. Hence \eqref{eq:dual-dim-id} yields the second bound and equality of the two gaps.

Theorem~\ref{thm:criterion} gives the first family. For the second, \eqref{eq:test} does not depend on the local dimension, so apply Theorem~\ref{thm:criterion} at local dimension $R - r$ and let $P'$ be the direct sum of the resulting local codes. Then $P' \cap M_{tR + R - r}$ contains a code of dimension $(t + 1)(R - r)$, which meets the first bound of \eqref{eq:deficit} with $r$ replaced by $R - r$. Equality of gaps gives
\begin{equation}\label{eq:dual-top}
 \dim_{\mathbb{F}_{q^{m}}}\bigl((P')^{\perp} \cap M_{tR + R - r}^{\perp}\bigr) = (\ell - t)r.
\end{equation}
Appending the next $r - u$ Moore rows as parity checks lowers the dimension of \eqref{eq:dual-top} by at most $r - u$. Applying \eqref{eq:deficit} at $j = (t + 1)R - u$ gives the matching upper bound:
\begin{equation}\label{eq:dual-sandwich}
 (\ell - t)r - (r - u)
 \leqslant \dim_{\mathbb{F}_{q^{m}}}\bigl((P')^{\perp} \cap M_{(t + 1)R - u}^{\perp}\bigr)
 \leqslant (\ell - 1 - t)r + u.
\end{equation}
Both endpoints of \eqref{eq:dual-sandwich} are equal, so each added parity check is independent. Now let $G \in \mathbb{F}_{q^{m}}^{b\times N}$ ($0 < b < N$) generate an $[N, b, N - b + 1]$ MRD code. By Lemma~\ref{lem:rank-tests}, $GB$ is nonsingular for every rank-$b$ matrix $B \in \mathbb{F}_{q}^{N\times b}$. Applying Lemma~\ref{lem:rank-tests} to $G$ as a parity-check matrix shows that the dual code has minimum rank distance $b + 1$. Every local factor of $(P')^{\perp}$ therefore has distance $R - r + 1$, and $M_{(t + 1)R - u}^{\perp}$ has distance $(t + 1)R - u + 1$. This equals \eqref{eq:target} at dimension $(\ell - 1 - t)r + u$.
\end{proof}

As an example, take the five groups of size $4$ over $\mathbb{F}_{2^{22}}$ from Section~\ref{sec:projective} with $t = 1$, $r = 3$, and $u = 2$. Each group has one local parity check. Among the first five Moore rows, two independent linear combinations already lie in the span of the five local checks, and the sixth Moore row adds one further condition. The parity-check matrix has rank $5 + (5 - 2) + 1 = 9$, defining an optimal $[20, 11, 7]$ code.

\section{Projective interpolation}\label{sec:projective}

We generalize the rational-function example \eqref{eq:intro-u} by replacing $0, 1$ with distinct elements of a subfield of $\mathbb{F}_{q^{m}}$ whose degree over $\mathbb{F}_{q}$ divides $R$, keeping the polynomial part as a group at infinity. We first record the denominator-clearing lemma used here and in Sections~\ref{sec:residue} and~\ref{subsec:short}.

\begin{lemma}\label{lem:denominators}
Let $E \subseteq \mathbb{F}_{q^{m}}$ with $\mathbb{F}_{q^{m}} = E(\theta)$. Suppose $g_{\nu} \in E[Z]$ are pairwise coprime with $g_{\nu}(\theta) \neq 0$, $\gcd(h_{\nu}, g_{\nu}) = 1$, and $p, f_{\nu} \in E[Z]$ with $\deg f_{\nu} < \deg g_{\nu}$ satisfy
\begin{equation}\label{eq:denom-rel}
 p(\theta) + \sum_{\nu}\frac{f_{\nu}(\theta)h_{\nu}(\theta)}{g_{\nu}(\theta)} = 0.
\end{equation}
Set $D = \prod_{\nu} g_{\nu}$. If $pD + \sum_{\nu} f_{\nu}h_{\nu}D/g_{\nu}$ has degree strictly less than $[\mathbb{F}_{q^{m}}:E]$, then $p = 0$ and $f_{\nu} = 0$ for all $\nu$.
\end{lemma}

\begin{proof}
Multiplying \eqref{eq:denom-rel} by $D(\theta)$ yields a polynomial in $E[Z]$ of degree less than $[\mathbb{F}_{q^{m}}:E]$ vanishing at $\theta$, which must vanish identically. Reducing modulo $g_{\nu}$ gives $f_{\nu}h_{\nu}D/g_{\nu} \equiv 0 \pmod{g_{\nu}}$. Because $h_{\nu}D/g_{\nu}$ is a unit modulo $g_{\nu}$ and $\deg f_{\nu} < \deg g_{\nu}$, we obtain $f_{\nu} = 0$ for every $\nu$, and then $pD = 0$ forces $p = 0$.
\end{proof}

\Needspace{10\baselineskip}
\begin{theorem}\label{thm:projective}
If $\ell \leqslant q^{\gcd(m, R)} + 1$, then there is a deterministic optimal construction over $\mathbb{F}_{q^{m}}$ for every admissible $r, k$ on a single common choice of evaluation groups. In particular, for $\ell \leqslant q + 1$ this holds at every $m \geqslant n$.
\end{theorem}

\begin{proof}
Set $e = \gcd(m, R)$, $E = \mathbb{F}_{q^{e}}$, and $B = R/e$, and choose a generator $\theta$ of $\mathbb{F}_{q^{m}}/E$. Write $V_{i} = \{f(\theta) : f \in E[Z], \ \deg f < i\}$ ($V_{0} = \{0\}$). Pick $\ell - 1$ distinct scalars $a \in E$, and assign to each finite label $a$ and to $\infty$ an $\mathbb{F}_{q}$-basis of
\begin{equation}\label{eq:proj-groups}
 U_{a} = \frac{V_{B}}{\theta^{B} - a}, \qquad U_{\infty} = V_{B}.
\end{equation}
Since $\ell B \leqslant [\mathbb{F}_{q^{m}}:E]$, we have $\dim_{E} V_{B} = B$, and whenever $\ell \geqslant 2$ we have $B < [\mathbb{F}_{q^{m}}:E]$ so $\theta^{B} - a \neq 0$; each group in \eqref{eq:proj-groups} therefore has $eB = R$ points. The denominators $Z^{B} - a$ are pairwise coprime because any two differ by a nonzero constant in $E$. Clearing denominators in an $E$-linear relation among elements of \eqref{eq:proj-groups} produces a polynomial of degree at most $\ell B - 1 < [\mathbb{F}_{q^{m}}:E]$, so Lemma~\ref{lem:denominators} (with $h_{\nu} = 1$) shows that the spaces \eqref{eq:proj-groups} sum directly over $E$ and yield $n$ $\mathbb{F}_{q}$-independent points.

Let $L$ be the monic $q^{e}$-linearized subspace polynomial of $V_{tB}$, and set $B_{j}(X) = L(\theta^{jB}X)$ for $0 \leqslant j \leqslant t$, each of $q$-degree $etB = tR$. For $x = f(\theta)/(\theta^{B} - a) \in U_{a}$ ($\deg f < B$),
\begin{equation}\label{eq:proj-shift}
 (\theta^{jB} - a^{j})x = f(\theta)\frac{\theta^{jB} - a^{j}}{\theta^{B} - a} \in V_{jB} \subseteq V_{tB}.
\end{equation}
Applying the $E$-linear map $L$ to \eqref{eq:proj-shift} yields $B_{j}(x) = a^{j}B_{0}(x)$ on $U_{a}$. If $B_{0}(x) = 0$, then $x \in \ker L = V_{tB}$, so $f(\theta) = (\theta^{B} - a)g(\theta)$ for some $g \in E[Z]$ with $\deg g < tB$. Both sides have degree below $(t + 1)B \leqslant [\mathbb{F}_{q^{m}}:E]$, so $f = (Z^{B} - a)g$ in $E[Z]$ and hence $f = 0$ since $\deg f < B$. Thus $B_{0}$ is injective on $U_{a}$. On $U_{\infty}$, every $B_{j}$ with $j < t$ vanishes. The top map $B_{t}$ is injective on $U_{\infty}$, since $\theta^{tB}, \ldots, \theta^{(t + 1)B - 1}$ are linearly independent modulo $V_{tB}$.

Now suppose $\sum_{j = 0}^{t} c_{j}B_{j} = 0$. Restricting to $U_{\infty}$ gives $c_{t} = 0$. Injectivity of $B_{0}$ on each $U_{a}$ then gives
\begin{equation}\label{eq:proj-vand}
 \sum_{j = 0}^{t - 1} c_{j}a^{j} = 0
\end{equation}
at all $\ell - 1 \geqslant t$ distinct finite labels $a \in E$. By \eqref{eq:proj-vand}, every $c_{j}$ vanishes. The polynomials $B_{0}, \ldots, B_{t}$ satisfy the basis condition of Section~\ref{subsec:algorithm}, and Theorem~\ref{thm:criterion} gives optimal codes of dimension $tr + u$ and minimum rank distance $n - tR - u + 1$.
\end{proof}

To execute the construction deterministically in $O(n^{3})$ operations in $\mathbb{F}_{q^{m}}$ (counting Frobenius as one operation), find an $\mathbb{F}_{q}$-basis of $E = \ker(\sigma^{e} - 1)$, choose the first $\ell - 1$ elements of $E$, compute $L$ on $1, \theta, \ldots, \theta^{tB - 1}$ via \eqref{eq:subspace-rec} over $E$, eliminate the upper coefficients using $B_{0}^{[u]}, \ldots, B_{0}^{[r - 1]}$, and evaluate on all $n$ points.

\begin{example}\label{ex:three-groups}
For the three groups \eqref{eq:intro-u} over $\mathbb{F}_{2^{11}} = \mathbb{F}_{2}(\theta)$ with $\theta^{11} + \theta^{2} + 1 = 0$, divide $(1, \theta, \theta^{2})$ by $\theta^{3}$, $\theta^{3} - 1$, and $1$, respectively, and represent $\sum_{i = 0}^{10} c_{i}\theta^{i}$ by the integer $\sum_{i = 0}^{10} c_{i}2^{i}$. Evaluating \eqref{eq:intro-dim3} yields the generator matrix of an optimal $[9, 3, 6]$ code with $(2, 2)$-rank locality:
\[
 \begin{pmatrix}
 1302 & 415 & 1031 & 1368 & 666 & 677 & 0 & 0 & 0 \\
 0 & 0 & 0 & 1368 & 666 & 677 & 312 & 1441 & 1097 \\
 494 & 136 & 1470 & 1453 & 1408 & 1457 & 1504 & 1676 & 590
 \end{pmatrix},
\]
whose first two rows directly exhibit \eqref{eq:intro-res}.
\end{example}

\section{Polynomial residue interpolation}\label{sec:residue}

In Section~\ref{sec:projective}, powers of $Z^{B}$ reduce to constants modulo $Z^{B} - a$. At layer $k = r + u$, it suffices to choose polynomials whose remainders modulo each denominator have degree below $r$: given monic degree-$R$ polynomials $g_{*}$ and $g_{1}, \ldots, g_{\ell}$ with $\deg(g_{*} - g_{v}) \leqslant r - u$, the $r + u$ polynomials
\[
 1, Z, \ldots, Z^{r - 1}, \qquad g_{*}, Zg_{*}, \ldots, Z^{u - 1}g_{*}
\]
reduce modulo $g_{v}$ to $Z^{i}(g_{*} - g_{v})$ ($0 \leqslant i < u$), all of degree at most $r - 1$. We formulate this construction for a general polynomial space, allowing a unit multiplier in each residue ring.

Fix a generator $\theta$ of $\mathbb{F}_{q^{m}}/\mathbb{F}_{q}$, put $P_{h} = \mathbb{F}_{q}[Z]_{< h}$ ($P_{0} = 0$) and $V_{h} = P_{h}(\theta)$, and let $L_{D} = A_{V_{D}}$ for $0 \leqslant D < m$.

\begin{lemma}\label{lem:nonzero}
Every coefficient of $L_{D}(X) = \sum_{i = 0}^{D} a_{i}X^{[i]}$ is nonzero. Consequently, if $v_{1}, \ldots, v_{k} \in \mathbb{F}_{q^{m}}$ are linearly independent over $\mathbb{F}_{q}$ and $k \leqslant D + 1$, then $L_{D}(v_{1}X), \allowbreak \ldots, \allowbreak L_{D}(v_{k}X)$ are linearly independent over $\mathbb{F}_{q^{m}}$.
\end{lemma}

\begin{proof}
For $D = 0$ we have $L_{0} = X$. For $D > 0$, the equations $L_{D}(\theta^{j}) = 0$ ($0 \leqslant j < D$) read
\[
 \sum_{i = 0}^{D} a_{i}(\theta^{[i]})^{j} = 0 \qquad (0 \leqslant j < D).
\]
Since $\theta^{[0]}, \ldots, \theta^{[D]}$ are distinct, every $D$ columns of this Vandermonde system are independent; because $a_{D} = 1$, no entry $a_{i}$ can vanish. For the second assertion, the coefficients of $X^{[0]}, \ldots, X^{[k - 1]}$ in $L_{D}(v_{j}X)$ form a $k\times k$ Moore matrix on $v_{1}, \ldots, v_{k}$ with column $i$ scaled by $a_{i} \neq 0$, which is nonsingular.
\end{proof}

\Needspace{10\baselineskip}
\begin{theorem}\label{thm:residue}
Let $\ell \geqslant 2$ and let $g_{1}, \ldots, g_{\ell} \in \mathbb{F}_{q}[Z]$ be pairwise coprime monic polynomials of degree $R$. Choose an integer $D$ and an $\mathbb{F}_{q}$-subspace $\mathcal{P}$ satisfying
\begin{equation}\label{eq:residue-params}
 r - 1 \leqslant D \leqslant n - R + r - 1, \qquad
 \mathcal{P} \subseteq P_{D + 1}, \qquad \dim_{\mathbb{F}_{q}}\mathcal{P} = k.
\end{equation}
Suppose that for every $1 \leqslant v \leqslant \ell$ there is a unit $b_{v} \in (\mathbb{F}_{q}[Z]/(g_{v}))^{\times}$ such that
\begin{equation}\label{eq:residue-test}
 \mathcal{P} \bmod g_{v} \subseteq b_{v}(P_{r} \bmod g_{v}).
\end{equation}
For an $\mathbb{F}_{q}$-basis $p_{1}, \ldots, p_{k}$ of $\mathcal{P}$, define
\begin{equation}\label{eq:residue-generator}
 x_{v, i} = \frac{\theta^{i}}{g_{v}(\theta)}, \qquad
 G_{j, (v, i)} = L_{D}\bigl(p_{j}(\theta)x_{v, i}\bigr)
 \qquad (0 \leqslant i < R).
\end{equation}
The row space of $G$ in \eqref{eq:residue-generator} is an $[n, k]_{\mathbb{F}_{q^{m}}}$ code of minimum rank distance at least $n - D$ with $(r, \delta)$-rank locality and local dimension $\dim_{\mathbb{F}_{q}}(\mathcal{P} \bmod g_{v})$ on group $v$. Setting $D = tR + u - 1$ gives an optimal code.
\end{theorem}

\begin{proof}
Since $R < m$, every $g_{v}(\theta)$ in \eqref{eq:residue-generator} is nonzero. Clearing denominators in an $\mathbb{F}_{q}$-linear relation among the $x_{v, i}$ gives a polynomial of degree at most $\ell R - 1 < m$. Applying Lemma~\ref{lem:denominators} with $p = 0$ and $h_{\nu} = 1$ proves that all $n$ points are $\mathbb{F}_{q}$-independent. Since $D < m$, the elements $p_{1}(\theta), \ldots, p_{k}(\theta)$ are also $\mathbb{F}_{q}$-independent. By Lemma~\ref{lem:nonzero}, the polynomials $L_{D}(p_{1}(\theta)X), \ldots, L_{D}(p_{k}(\theta)X)$ are independent over $\mathbb{F}_{q^{m}}$ of $q$-degree at most $D < n$. By \eqref{eq:ev-rank}, the code has dimension $k$ and minimum rank distance at least $n - D$.

Fix $v$ and write $g = g_{v}$ and $b = b_{v}$. For each $p \in \mathcal{P}$, \eqref{eq:residue-test} gives a unique $h \in P_{r}$ with $p \equiv bh \pmod{g}$. Given $z \in P_{R}$, let $\widetilde{z} \in P_{R}$ be the remainder of $bz$ modulo $g$. Then $pz \equiv h\widetilde{z} \pmod{g}$, so
\begin{equation}\label{eq:pz-div}
 pz - h\widetilde{z} = gQ, \qquad \deg Q \leqslant D - 1.
\end{equation}
Indeed, $\deg(pz) \leqslant D + R - 1$ and $\deg(h\widetilde{z}) \leqslant r + R - 2 \leqslant D + R - 1$. Since $Q(\theta) \in V_{D} = \ker L_{D}$, evaluating \eqref{eq:pz-div} at $\theta$ and dividing by $g(\theta)$ yields
\begin{equation}\label{eq:ld-replace}
 L_{D}\!\left(\frac{p(\theta)z(\theta)}{g(\theta)}\right)
 = L_{D}\!\left(\frac{h(\theta)\widetilde{z}(\theta)}{g(\theta)}\right).
\end{equation}
Multiplication by the unit $b$ permutes residue classes modulo $g$ $\mathbb{F}_{q}$-linearly. Using \eqref{eq:ld-replace}, we pass to the basis of $V_{R}/g(\theta)$ given by the $\widetilde{z}(\theta)/g(\theta)$ and replace each $p$ by $h$.

Set $s = D - r + 1$. We verify that
\begin{equation}\label{eq:ld-ls-span}
 \operatorname{span}_{\mathbb{F}_{q^{m}}}\{L_{D}(\theta^{i}X) : 0 \leqslant i < r\}
 = \operatorname{span}_{\mathbb{F}_{q^{m}}}\{L_{s}^{[i]} : 0 \leqslant i < r\}.
\end{equation}
Both sides lie in the subspace of polynomials in $\mathcal{L}_{D}$ vanishing on $V_{s}$ (on the left since $\theta^{i}V_{s} \subseteq V_{D}$), which has dimension $D + 1 - s = r$ by Moore rank. Lemma~\ref{lem:nonzero} gives dimension $r$ on the left, and distinct $q$-degrees give dimension $r$ on the right (including $s = 0$, where $L_{0} = X$). This proves \eqref{eq:ld-ls-span}. Next, suppose $z(\theta)/g(\theta) \in V_{s}$, so that
\begin{equation}\label{eq:ls-inj}
 z(\theta) = c(\theta)g(\theta)
\end{equation}
for some $c \in P_{s}$. By \eqref{eq:residue-params}, $s + R \leqslant n \leqslant m$, so \eqref{eq:ls-inj} lifts to $z = cg$ in $\mathbb{F}_{q}[Z]$. Since $\deg z < R$, we get $z = 0$, so $L_{s}$ is injective on $V_{R}/g(\theta)$.

By \eqref{eq:ld-ls-span}, the local projection of $G$ lies in the $[R, r, R - r + 1]$ Gabidulin code generated by the $L_{s}$-images of the local basis. Since the coefficient vectors of the remainders $h \in P_{r}$ lie in $\mathbb{F}_{q}^{r}$, their rank over $\mathbb{F}_{q^{m}}$ equals their rank over $\mathbb{F}_{q}$, namely $\dim_{\mathbb{F}_{q}}(\mathcal{P} \bmod g)$. At $D = tR + u - 1$, $n - D$ matches \eqref{eq:target}.
\end{proof}

\begin{corollary}\label{cor:leading}
Let $k = r + u$ ($1 \leqslant u \leqslant r$) and $\ell \geqslant 2$. Suppose pairwise coprime monic degree-$R$ polynomials $g_{1}, \ldots, g_{\ell} \in \mathbb{F}_{q}[Z]$ share a monic degree-$R$ polynomial $g_{*}$ with
\begin{equation}\label{eq:lead-diff}
 \deg(g_{*} - g_{v}) \leqslant r - u \qquad (1 \leqslant v \leqslant \ell).
\end{equation}
Then $\mathcal{P} = P_{r} + g_{*}P_{u}$ and $D = R + u - 1$ in Theorem~\ref{thm:residue} give an optimal code over every prescribed $\mathbb{F}_{q^{m}}$ with $m \geqslant n$.
\end{corollary}

\begin{proof}
Nonzero elements of $P_{r}$ have degree below $r$, and nonzero elements of $g_{*}P_{u}$ have degree at least $R > r$. Their sum is direct of dimension $r + u$. Modulo $g_{v}$, the second summand reduces to $(g_{*} - g_{v})P_{u} \subseteq P_{r}$ by \eqref{eq:lead-diff}, verifying \eqref{eq:residue-test} with $b_{v} = 1$. Also $r - 1 \leqslant D \leqslant n - R + r - 1$.
\end{proof}

Partitioning the $I_{q}(R)$ monic irreducibles of degree $R$ over $\mathbb{F}_{q}$ by their $\delta + u - 2$ coefficients of $Z^{r - u + 1}, \ldots, Z^{R - 1}$, any member of a class can serve as $g_{*}$ in \eqref{eq:lead-diff}, so the largest class yields
\begin{equation}\label{eq:residue-count}
 2 \leqslant \ell \leqslant \left\lfloor \frac{I_{q}(R)}{q^{\delta + u - 2}} \right\rfloor.
\end{equation}
For fixed $q, \delta, u$, the right-hand side of \eqref{eq:residue-count} is asymptotic to $q^{R - \delta - u + 2}/R$ as $R \to \infty$, since proper subfields of $\mathbb{F}_{q^{R}}$ contribute $o(q^{R})$ elements. Given $g_{v}$ and a basis of $\mathcal{P}$, evaluating \eqref{eq:residue-generator} uses polynomially many operations in $\mathbb{F}_{q^{m}}$, whereas finding a class deterministically by enumerating monic degree-$R$ polynomials and testing irreducibility takes at most $q^{R}$ tests.

\begin{example}\label{ex:residue}
Over $\mathbb{F}_{2}$ with $R = 6$, $r = 5$, and $u = 1$, the five irreducible polynomials encoded in binary (bit $i$ for $Z^{i}$) by $97, 103, 109, 115, 117$ agree on the top two coefficients, so their pairwise differences have degree at most $4$. Corollary~\ref{cor:leading} yields an optimal $[30, 6, 24]$ code over $\mathbb{F}_{2^{31}}$, where Theorem~\ref{thm:projective} allows only $3$ groups.
\end{example}

\Needspace{10\baselineskip}
\begin{theorem}\label{thm:residue-ceiling}
Let $2 \leqslant t < \ell$, $D = tR + u - 1$, and $k = tr + u$. If $\mathcal{P} \subseteq P_{D + 1}$ has dimension $k$ over $\mathbb{F}_{q}$ and its reductions modulo $\ell$ pairwise coprime degree-$R$ polynomials $g_{1}, \ldots, g_{\ell}$ each have dimension at most $r$, then
\begin{equation}\label{eq:ceiling}
 \ell \leqslant q^{R - r} + t - 1.
\end{equation}
\end{theorem}

\begin{proof}
Set $a = R - r$ and $W = \mathcal{P}^{\perp} \subseteq P_{D + 1}^{*}$, so that $\dim_{\mathbb{F}_{q}} W = D + 1 - k = ta$. For each $v$, pull back an $a$-dimensional space of linear forms on $\mathbb{F}_{q}[Z]/(g_{v})$ vanishing on $\mathcal{P} \bmod g_{v}$ to obtain an $a$-dimensional subspace $J_{v} \subseteq W$. For any $t$ indices, the product of the corresponding $g_{v}$ has degree $tR \leqslant D + 1$, so the Chinese remainder theorem makes reduction surjective and dualizing shows that any $t$ of the $J_{v}$ form a direct sum.

Let $\overline{W}$ be the quotient of $W$ by the direct sum of $t - 2$ of the spaces $J_{v}$, so $\dim_{\mathbb{F}_{q}} \overline{W} = 2a$. The remaining $\ell - t + 2$ subspaces project to $a$-dimensional subspaces of $\overline{W}$ meeting pairwise only at $0$. Counting their disjoint nonzero vectors gives
\begin{equation}\label{eq:ceiling-count}
 (\ell - t + 2)(q^{a} - 1) \leqslant q^{2a} - 1.
\end{equation}
Dividing \eqref{eq:ceiling-count} by $q^{a} - 1$ gives \eqref{eq:ceiling}.
\end{proof}

\section{Frobenius operator interpolation}\label{sec:semi}

\subsection{Semilinear operators}

Take $q = 2$, $R = 8$, and $m = 63$. The length condition $8\ell \leqslant 63$ permits $7$ repair groups, whereas Theorem~\ref{thm:projective} gives only $3$. Pick an $\mathbb{F}_{2}$-basis $a_{1}, \ldots, a_{7}$ of $\mathbb{F}_{2^{7}}$. We build an $8$-dimensional binary subspace $U \subseteq \mathbb{F}_{2^{63}}$ whose translates $a_{v}U$ form a direct sum and admit interpolation at every dimension.

In general, let $T$ be a linearized polynomial of $q$-degree $R$ fixing an $R$-dimensional $\mathbb{F}_{q}$-subspace $U \subseteq \mathbb{F}_{q^{m}}$ pointwise, with $j$-fold iterate $T^{j}$ ($T^{0}(X) = X$). Whenever $T(ax) = a^{[R]}T(x)$ holds for all $a$ in a subfield $E \subseteq \mathbb{F}_{q^{m}}$, induction gives
\begin{equation}\label{eq:tj-act}
 T^{j}(ab) = a^{[jR]}b \qquad (a \in E, \ b \in U),
\end{equation}
so for $a \neq 0$ the map $T^{j}$ acts on $aU$ as multiplication by $a^{[jR]}/a$. The next lemma constructs operators $T$ for which an $\mathbb{F}_{q}$-basis of $U$ remains linearly independent over $E$.

\begin{lemma}\label{lem:fixed}
Let $s \mid m$ with $\gcd(s, R) = 1$, and let $P(Z) = \sum_{i = 0}^{R} p_{i}Z^{i} \in \mathbb{F}_{q}[Z]$ be a degree-$R$ divisor of $Z^{m} - 1$ whose nonzero positive-index terms all satisfy $i \equiv R \pmod{s}$. Set
\begin{equation}\label{eq:fixed-setup}
 E = \mathbb{F}_{q^{s}}, \qquad U = \ker P(\sigma), \qquad
 T(x) = -p_{0}^{-1}\sum_{i = 1}^{R} p_{i} x^{[i]}.
\end{equation}
Then $\dim_{\mathbb{F}_{q}} U = R$, $T$ fixes $U$ pointwise, and every $\mathbb{F}_{q}$-basis of $U$ is linearly independent over $E$.
\end{lemma}

\begin{proof}
In a normal basis of $\mathbb{F}_{q^{m}}/\mathbb{F}_{q}$, $\sigma$ acts as multiplication by $Z$ on $\mathbb{F}_{q}[Z]/(Z^{m} - 1)$. Factor $Z^{m} - 1 = PQ$. A class $f \bmod (Z^{m} - 1)$ lies in $\ker(P\cdot)$ if and only if $Q \mid f$. Hence $Q, ZQ, \ldots, Z^{R - 1}Q$ form an $\mathbb{F}_{q}$-basis of $U = \ker P(\sigma)$, even if $\gcd(P, Q) \neq 1$.

Since $p_{0} \neq 0$, the equation $P(\sigma)x = 0$ is equivalent to $T(x) = x$. Every positive index $i$ with $p_{i} \neq 0$ satisfies $i \equiv R \pmod{s}$, so $a^{[i]} = a^{[R]}$ for $a \in E$. By \eqref{eq:fixed-setup},
\begin{equation}\label{eq:t-semilin}
 T(ax) = a^{[R]}T(x) \qquad (a \in E, \ x \in \mathbb{F}_{q^{m}}).
\end{equation}

Assume for contradiction that an $\mathbb{F}_{q}$-basis of $U$ is dependent over $E$. Pick a shortest nontrivial relation $b_{1} + \sum_{i = 2}^{j} c_{i}b_{i} = 0$ ($c_{i} \in E$). Applying $T$ via \eqref{eq:t-semilin} and subtracting the relation gives
\begin{equation}\label{eq:short-rel}
 \sum_{i = 2}^{j}(c_{i}^{[R]} - c_{i})b_{i} = 0,
\end{equation}
since $T$ fixes every $b_{i}$. Minimality of $j$ in \eqref{eq:short-rel} gives $c_{i}^{[R]} = c_{i}$ for all $i$. Since $\gcd(R, s) = 1$, the fixed field of $\sigma^{R}$ on $E$ is $\mathbb{F}_{q}$. Every $c_{i}$ therefore lies in $\mathbb{F}_{q}$, contradicting $\mathbb{F}_{q}$-independence of the $b_{i}$.
\end{proof}

\Needspace{10\baselineskip}
\begin{theorem}\label{thm:semi}
Under the hypotheses of Lemma~\ref{lem:fixed}, if $\ell \leqslant s$ then deterministic optimal codes exist in $\mathbb{F}_{q^{m}}^{n}$ for all admissible $r, k$ on a common choice of evaluation groups. In particular, if $R$ is a power of $\operatorname{char}\mathbb{F}_{q}$ and
\begin{equation}\label{eq:semi-family}
 R^{2} - 1 \mid m, \qquad \ell \leqslant R - 1,
\end{equation}
all admissible dimensions are attained on common groups, even when $\gcd(m, R) = 1$ and $\ell > q + 1$.
\end{theorem}

\begin{proof}
Pick an $\mathbb{F}_{q}$-basis $b_{1}, \ldots, b_{R}$ of $U$ and $\ell$ elements $a_{1}, \ldots, a_{\ell}$ of an $\mathbb{F}_{q}$-basis of $E$. Place $a_{v}b_{1}, \ldots, a_{v}b_{R}$ in group $v$. Collecting an $\mathbb{F}_{q}$-linear relation among these $n$ points by $i$ gives
\begin{equation}\label{eq:semi-indep}
 \sum_{i = 1}^{R}\left(\sum_{v = 1}^{\ell} c_{vi}a_{v}\right)b_{i} = 0 \qquad (c_{vi} \in \mathbb{F}_{q}).
\end{equation}
By Lemma~\ref{lem:fixed}, every inner sum in \eqref{eq:semi-indep} is zero. Linear independence of $a_{1}, \ldots, a_{\ell}$ over $\mathbb{F}_{q}$ then forces $c_{vi} = 0$ for all $v, i$.

Index rows by $(j, h)$ with $0 \leqslant j < t$, $0 \leqslant h < r$ and $j = t$, $0 \leqslant h < u$. By \eqref{eq:tj-act}, no coefficient elimination is needed to form
\begin{equation}\label{eq:semi-gen}
 G_{(j, h), (v, i)} = \bigl(T^{j}(a_{v}b_{i})\bigr)^{[h]} = a_{v}^{[jR + h]}b_{i}^{[h]}.
\end{equation}
Within group $v$, rows with the same $h$ in \eqref{eq:semi-gen} are proportional, and those with $j = 0$ give the first $\min(k, r)$ Moore rows on the local points. Globally, the polynomials $(T^{j})^{[h]}$ have distinct $q$-degrees $jR + h \leqslant tR + u - 1$, so \eqref{eq:ev-rank} and \eqref{eq:target} prove dimension $k$ and minimum rank distance $d$.

For \eqref{eq:semi-family}, set $s = R - 1$ and $P(Z) = Z^{R} + Z - 1$, so $T(x) = x^{[R]} + x^{[1]}$. Because $R$ is a power of $\operatorname{char}\mathbb{F}_{q}$ and $Z^{R} \equiv 1 - Z \pmod{P}$,
\[
 Z^{R^{2}} \equiv (1 - Z)^{R} = 1 - Z^{R} \equiv Z \pmod{P}.
\]
Since $Z$ is a unit modulo $P$, we obtain $P \mid Z^{R^{2} - 1} - 1 \mid Z^{m} - 1$. Also $s \mid m$, $\gcd(s, R) = 1$, and $R \equiv 1 \pmod{s}$, so Lemma~\ref{lem:fixed} applies.
\end{proof}

Computing bases of $U = \ker P(\sigma)$ and $E = \ker(\sigma^{s} - 1)$ over $\mathbb{F}_{q}$ uses $O(m^{3})$ operations in $\mathbb{F}_{q}$; tabulating Frobenius powers of the $a_{v}$ up to $tR + u - 1$ and of the $b_{i}$ up to $\min(k, r) - 1$ reduces forming \eqref{eq:semi-gen} to $kn$ multiplications in $\mathbb{F}_{q^{m}}$.

\begin{example}\label{ex:operator-63}
Take $q = 2$, $R = 8$, $\ell = 7$, and $\mathbb{F}_{2^{63}} = \mathbb{F}_{2}[Z]/(Z^{63} + Z + 1)$, with $U = \ker(\sigma^{8} + \sigma - 1)$ and $E = \ker(\sigma^{7} - 1)$. For $r = u = 4$ and $t = 3$, the first four Frobenius shifts of $X, T, T^{2}, T^{3}$ have maximum $2$-degree $27$ and generate an optimal $[56, 16, 29]$ code.
\end{example}

More generally, choosing $R = 2^{a}$, $\ell = R - 1$, $m = R^{2} - 1$, $r = R/2$, and $k = R^{2}/4$ gives $n = R(R - 1)$ with
\[
 \gcd(m, R) = 1, \qquad \frac{m}{n} = 1 + \frac{1}{R}, \qquad
 \frac{k}{n} \longrightarrow \frac{1}{4}, \qquad d = \frac{n}{2} + 1.
\]

\subsection{Inequivalence to the construction from scalar powers}\label{sec:separation}

For comparison, consider a generator matrix with distinct scalars $\eta_{v} \in \mathbb{F}_{q^{m}}$ and $\mathbb{F}_{q}$-independent local points $y_{v1}, \ldots, y_{vR}$ given by
\begin{equation}\label{eq:ordinary}
 (\eta_{v}^{j} y_{vi})^{[h]}, \qquad
 \begin{cases}
 0 \leqslant j < t, \quad 0 \leqslant h < r, \\
 j = t, \quad 0 \leqslant h < u.
 \end{cases}
\end{equation}
In any linear relation among the rows of \eqref{eq:ordinary}, local Moore independence forces the coefficient of $(y_{v1}, \ldots, y_{vR})^{[h]}$ to vanish in every group $v$. This gives a polynomial of degree at most $t$ vanishing at the $\ell > t$ distinct elements $\eta_{v}^{[h]}$, so \eqref{eq:ordinary} has full row rank $k$. Two $\mathbb{F}_{q^{m}}$-linear codes $\mathcal{C}, \mathcal{C}' \subseteq \mathbb{F}_{q^{m}}^{n}$ are \emph{semilinearly rank-equivalent}~\cite{berger} if
\begin{equation}\label{eq:semilin-eq}
 \mathcal{C}' = \mathcal{C}^{\tau}M
\end{equation}
for some $\tau \in \operatorname{Aut}(\mathbb{F}_{q^{m}})$ and $M \in \operatorname{GL}_{n}(\mathbb{F}_{q})$. Nonzero scalar factors act trivially on $\mathbb{F}_{q^{m}}$-subspaces.

\Needspace{10\baselineskip}
\begin{theorem}\label{thm:separate}
Take $P(Z) = Z^{R} + Z - 1$ and $s = R - 1$ in Theorem~\ref{thm:semi}. Put $e = t$ if $u = r$, and $e = t - 1$ if $u < r$. Assume $e \geqslant 2$. If $\ell > e + 2q$, or if $q = 2$ and $\ell \geqslant e + 4$, then the resulting code $\mathcal{C}$ is not semilinearly rank-equivalent to any code generated by \eqref{eq:ordinary}.
\end{theorem}

\begin{proof}
Suppose \eqref{eq:semilin-eq} maps $\mathcal{C}$ onto a code $\mathcal{C}'$ generated by \eqref{eq:ordinary}. Since $M$ may mix coordinates from different groups, we first construct an invariant subspace without using the partition.

In both \eqref{eq:semi-gen} and \eqref{eq:ordinary}, the rows with $0 \leqslant j \leqslant e$ occur with all $r$ Frobenius shifts $0 \leqslant h < r$. Let $H_{e}$ be the $(e + 1)$-dimensional span of these rows at $h = 0$. We show that
\begin{equation}\label{eq:he-inter}
 H_{e} = \bigcap_{a = 0}^{r - 1} \mathcal{C}^{[-a]}
\end{equation}
in either family. Inclusion from left to right holds by definition of $e$. Conversely, suppose $c, c^{[1]}, \ldots, c^{[r - 1]} \in \mathcal{C}$. Set $z_{v} = (y_{v1}, \ldots, y_{vR})$ for \eqref{eq:ordinary} and $z_{v} = (a_{v}b_{1}, \ldots, a_{v}b_{R})$ for \eqref{eq:semi-gen}. Each local code is $L_{r}(z_{v})$, so \eqref{eq:lj-inter} gives
\begin{equation}\label{eq:c-local-line}
 c|_{\Gamma_{v}} \in \bigcap_{a = 0}^{r - 1} L_{r}(z_{v})^{[-a]} = \mathbb{F}_{q^{m}} z_{v},
 \qquad c^{[r - 1]}|_{\Gamma_{v}} \in \mathbb{F}_{q^{m}} z_{v}^{[r - 1]}.
\end{equation}
Write $c^{[r - 1]}$ in the generator basis and group terms by $h$. On group $v$, the $h$-th sum lies in $\mathbb{F}_{q^{m}} z_{v}^{[h]}$, whereas $c^{[r - 1]}|_{\Gamma_{v}} \in \mathbb{F}_{q^{m}} z_{v}^{[r - 1]}$ by \eqref{eq:c-local-line}. Independence of $z_{v}, \ldots, z_{v}^{[r - 1]}$ forces every $h < r - 1$ contribution to vanish on every group. Thus $c^{[r - 1]} \in H_{e}^{[r - 1]}$, establishing \eqref{eq:he-inter}. As in~\cite{hm}, $M$ has entries in $\mathbb{F}_{q}$ and $\tau$ commutes with $\sigma$, so \eqref{eq:semilin-eq} yields
\begin{equation}\label{eq:he-inv}
 \bigcap_{a = 0}^{r - 1} (\mathcal{C}')^{[-a]} = \left(\bigcap_{a = 0}^{r - 1} \mathcal{C}^{[-a]}\right)^{\tau} M.
\end{equation}

Let $G \in \mathbb{F}_{q^{m}}^{(e + 1)\times n}$ generate $H_{e}$ and let $W \subseteq \mathbb{F}_{q^{m}}^{e + 1}$ be the $\mathbb{F}_{q}$-span of its columns. The weight of a projective point $P \in \operatorname{PG}(e, \mathbb{F}_{q^{m}})$ with respect to $W$ is $\dim_{\mathbb{F}_{q}}(W \cap P)$~\cite{abnr}. By \eqref{eq:he-inv}, the corresponding generator for $\mathcal{C}'$ has the form $SG^{\tau}M$ with $S \in \operatorname{GL}_{e + 1}(\mathbb{F}_{q^{m}})$. Right multiplication by $M$ preserves the $\mathbb{F}_{q}$-column span, so $P \mapsto SP^{\tau}$ preserves point weights. For \eqref{eq:ordinary}, the $R$ columns of group $v$ in $H_{e}$ are the $\mathbb{F}_{q}$-independent multiples of $(1, \eta_{v}, \ldots, \eta_{v}^{e})^{\top}$ by $y_{v1}, \ldots, y_{vR}$. Each of the $\ell$ points $[1 : \eta_{v} : \cdots : \eta_{v}^{e}]$ therefore has weight at least $R \geqslant 2$.

We now determine all points of weight at least $2$ for the operator code. Put $A = \operatorname{span}_{\mathbb{F}_{q}}\{a_{1}, \ldots, a_{\ell}\}$, so that
\begin{equation}\label{eq:w-op}
 W = \bigl\{(x, T(x), \ldots, T^{e}(x)) : x \in \textstyle\bigoplus_{v = 1}^{\ell} a_{v}U\bigr\}.
\end{equation}
Any point meeting \eqref{eq:w-op} nontrivially has nonzero first coordinate. Since $e \geqslant 2$, write its first three coordinates as $(1, \lambda, \mu)$. If the point has weight at least $2$, then $T(x) = \lambda x$ and $T^{2}(x) = \mu x$ on an $\mathbb{F}_{q}$-subspace of dimension at least $2$. Substituting $T(x) = x^{[R]} + x^{[1]}$ into $T(\lambda x) = \mu x$ gives
\begin{equation}\label{eq:t-lambda}
 0 = T(\lambda x) - \mu x = (\lambda^{[R]}\lambda - \mu)x + (\lambda^{[1]} - \lambda^{[R]})x^{[1]}.
\end{equation}
The right-hand side of \eqref{eq:t-lambda} has $q$-degree at most $1$ and vanishes on a space of $\mathbb{F}_{q}$-dimension at least $2$, so both coefficients vanish. In particular $\lambda^{[R]} = \lambda^{[1]}$, which gives $\lambda^{[R - 1]} = \lambda$ and hence $\lambda \in E$. Expand $x = \sum_{i = 1}^{R} c_{i}b_{i}$ with $c_{i} \in A \subseteq E$. Since $c_{i}^{[R]} = c_{i}^{q}$ on $E$, the equation $T(x) = \lambda x$ becomes
\begin{equation}\label{eq:ci-eig}
 \sum_{i = 1}^{R}(c_{i}^{q} - \lambda c_{i})b_{i} = 0.
\end{equation}
By Lemma~\ref{lem:fixed}, every coefficient $c_{i}^{q} - \lambda c_{i} \in E$ in \eqref{eq:ci-eig} is zero. Fix a nonzero coefficient $\alpha$ of one solution. Every coefficient of every solution satisfies $(c_{i}/\alpha)^{q} = c_{i}/\alpha$, so $c_{i} \in \mathbb{F}_{q}\alpha$ and $x \in \alpha U$. Conversely, $R \equiv 1 \pmod{s}$ gives $T^{j}(\alpha b) = \alpha^{[j]}b$ for all $b \in U$. Every point of weight at least $2$ has the form
\begin{equation}\label{eq:op-point}
 P = [\alpha : \alpha^{[1]} : \cdots : \alpha^{[e]}], \qquad
 W \cap P = \{(\alpha b, \alpha^{[1]}b, \ldots, \alpha^{[e]}b) : b \in U\},
\end{equation}
and its weight is exactly $R$.

Let $P_{v}$ be the preimage of $[1 : \eta_{v} : \cdots : \eta_{v}^{e}]$ with parameter $\alpha_{v}$ in \eqref{eq:op-point}. Pulling back the column span of \eqref{eq:ordinary} and projecting to the first coordinate yields
\[
 W = \sum_{v = 1}^{\ell}(W \cap P_{v}), \qquad
 \bigoplus_{v = 1}^{\ell} a_{v}U = \sum_{v = 1}^{\ell} \alpha_{v}U.
\]
Comparing $\mathbb{F}_{q}$-dimensions shows that $\sum_{v = 1}^{\ell} \alpha_{v}U$ is direct; fixing any $0 \neq b \in U$ shows that $\alpha_{1}, \ldots, \alpha_{\ell}$ are $\mathbb{F}_{q}$-independent.

Finally, project both sets of $\ell$ points to $\operatorname{PG}(2, \mathbb{F}_{q^{m}})$ by quotienting $\mathbb{F}_{q^{m}}^{e + 1}$ by the span of the first $e - 2$ points (trivial when $e = 2$); the respective Vandermonde and Moore matrices have rank $e - 2$, so both quotients have dimension $3$. The induced semilinear equivalence preserves the existence of a nonzero homogeneous quadratic vanishing on the remaining $\ell - e + 2$ projected points. On the scalar side, linear forms vanishing at the center correspond to multiples of $\prod_{v = 1}^{e - 2}(Z - \eta_{v})$ by $1, Z, Z^{2}$, sending the remaining points to $[1 : \eta_{v} : \eta_{v}^{2}]$ on the conic $X_{0}X_{2} = X_{1}^{2}$. On the operator side, letting $L$ be the subspace polynomial of $\operatorname{span}_{\mathbb{F}_{q}}\{\alpha_{1}, \ldots, \alpha_{e - 2}\}$, the forms $L, L^{[1]}, L^{[2]}$ vanish at the center and map the remaining points to
\begin{equation}\label{eq:proj-op}
 [w : w^{q} : w^{q^{2}}] = [1 : z : z^{q + 1}], \qquad
 w = L(\alpha_{v}), \quad z = w^{q - 1}.
\end{equation}
Since $\ker L = \operatorname{span}_{\mathbb{F}_{q}}\{\alpha_{1}, \ldots, \alpha_{e - 2}\}$, the $\ell - e + 2$ values $w = L(\alpha_{v})$ are $\mathbb{F}_{q}$-independent, so the corresponding $z = w^{q - 1}$ in \eqref{eq:proj-op} are pairwise distinct. Evaluating any nonzero quadratic form at $(1, z, z^{q + 1})$ yields a nonzero polynomial in $z$, as the six exponents
\begin{equation}\label{eq:quad-exps}
 0, \ 1, \ 2, \ q + 1, \ q + 2, \ 2q + 2
\end{equation}
are distinct. When $\ell > e + 2q$, the $\ell - e + 2$ distinct roots exceed the degree bound $2q + 2$ in \eqref{eq:quad-exps}, a contradiction. Over $\mathbb{F}_{2}$, we have $z = w$ and the exponents \eqref{eq:quad-exps} are $0, 1, 2, 3, 4, 6$. When $\ell \geqslant e + 4$, pick six projected points with parameters $w_{1}, \ldots, w_{6}$; any nonzero degree-$6$ polynomial vanishing on them is a scalar multiple of $\prod_{i = 1}^{6}(Z - w_{i})$, whose $Z^{5}$-coefficient $w_{1} + \cdots + w_{6}$ is nonzero by binary independence, contradicting the missing exponent $5$ in \eqref{eq:quad-exps}.
\end{proof}

\begin{example}
In Example~\ref{ex:operator-63}, the $[56, 16, 29]$ code has $t = e = 3$ and $\ell = 7 = e + 4$. Projecting from one point leaves six points in \eqref{eq:proj-op}. The binary case of Theorem~\ref{thm:separate} establishes semilinear rank-inequivalence to every code in \eqref{eq:ordinary}.
\end{example}

\subsection{A construction from relative Frobenius eigenspaces}

Suppose a linearized polynomial $D$ satisfies $D(x) = \lambda_{v}x$ on group $v$ and is linear over a subfield containing all $\lambda_{v}$. Then $D^{j}(x) = \lambda_{v}^{j}x$ on group $v$. Taking $D$ as a polynomial in a relative Frobenius automorphism gives codes whose parameters also satisfy Theorem~\ref{thm:projective}, with the property that each generator entry has only one nonzero term in a power basis.

\begin{proposition}\label{prop:commuting}
Write $Q = q^{s}$ and $E = \mathbb{F}_{Q}$, and let $W \subseteq E$ be an additive subgroup of size $A$ with $1 < A < Q$. Set
\begin{equation}\label{eq:comm-params}
 m = s(Q - 1), \qquad R = sA, \qquad \ell = Q/A - 1, \qquad n = s(Q - A).
\end{equation}
Then $R \nmid m$, and a deterministic optimal code over $\mathbb{F}_{q^{m}}$ exists for every admissible $r, k$ on these groups or any subset of them.
\end{proposition}

\begin{proof}
Choose a generator $\omega$ of $E^{\times}$ and a root $z \in \mathbb{F}_{q^{m}}$ of $Z^{Q - 1} - \omega$. For $\tau = \sigma^{s}$, we have
\begin{equation}\label{eq:tau-eig}
 \tau^{i}(z) = z^{Q^{i}} = \omega^{i}z, \qquad \tau(z^{j}) = \omega^{j}z^{j}.
\end{equation}
By \eqref{eq:tau-eig}, the $E$-orbit of $z$ has size $Q - 1$, so $Z^{Q - 1} - \omega$ is irreducible over $E$ and $1, z, \ldots, z^{Q - 2}$ is an $E$-eigenbasis of $\tau$.

Define
\begin{equation}\label{eq:comm-op}
 f(Z) = \prod_{w \in W}(Z - w), \qquad D = f(\tau).
\end{equation}
Translation by $W$ permutes the factors of $f$, so the fibres of $f$ on $E$ are the cosets of $W$. Fix an $\mathbb{F}_{q}$-basis $b_{1}, \ldots, b_{s}$ of $E$. For each nonzero coset $B \neq W$, put the $sA$ points $b_{i}z^{j}$ ($\omega^{j} \in B$) into group $B$. Eigenbasis independence gives $n$ $\mathbb{F}_{q}$-independent points. By \eqref{eq:tau-eig} and \eqref{eq:comm-op}, $D$ acts on group $B$ as multiplication by $\lambda_{B} = f(\beta)$ ($\beta \in B$), and $E$-linearity gives $D^{j}(x) = \lambda_{B}^{j}x$. Evaluating $(D^{j})^{[h]}$ for $0 \leqslant j < t$, $0 \leqslant h < r$ and $j = t$, $0 \leqslant h < u$ gives distinct $q$-degrees $jR + h \leqslant tR + u - 1$ and local rows inside the first $r$ Moore rows. Optimality follows from \eqref{eq:ev-rank} and \eqref{eq:target}. Since $A$ is a positive power of $\operatorname{char}\mathbb{F}_{q}$ and is coprime to $Q - 1$, \eqref{eq:comm-params} gives $R \nmid m$.
\end{proof}

In the binomial basis $z^{j}$, reducing exponents via $z^{Q - 1} = \omega$ computes the generator matrix in $O(kn)$ operations in $E$ once Frobenius powers are tabulated; in an arbitrary presentation of $\mathbb{F}_{q^{m}}$, the same eigenspaces are found by solving $(\tau - \omega^{j})x = 0$ over $E$. Since $\gcd(m, R) = s$ and $\ell < Q$, these parameters also satisfy Theorem~\ref{thm:projective}.

\begin{example}\label{ex:operator-60}
Take $q = 2$, $s = 4$, and $W = \mathbb{F}_{2}$ in Proposition~\ref{prop:commuting}, using the seven nonzero cosets $\{\beta, \beta + 1\}$ of $W$ in $E = \mathbb{F}_{16}$. On the corresponding eigenspaces of $\tau(x) = x^{[4]}$, the operator $\tau^{2} + \tau$ acts as multiplication by $\beta^{2} + \beta$. At $r = u = 4$ and $t = 3$, this yields an optimal $[56, 16, 29]$ code over $\mathbb{F}_{2^{60}}$; the supplementary files give the groups and matrix modulo $Z^{60} + Z + 1$.
\end{example}

\begin{proposition}\label{prop:scalar-gap}
Let $D \in \mathcal{L}_{R}$ have $q$-degree $R$, and let $U \subseteq \mathbb{F}_{q^{m}}$ have $\mathbb{F}_{q}$-dimension $R$ with $D(x) = \lambda x$ for all $x \in U$. The following conditions are equivalent:
\begin{enumerate}
\item $D^{2}(x) = \lambda^{2}x$ for all $x \in U$;
\item $\lambda U \subseteq U$;
\item $D(\lambda X) = \lambda D(X)$ in $\mathbb{F}_{q^{m}}[X]$.
\end{enumerate}
When \textup{(1)} holds on $\ell$ such groups with pairwise distinct labels $\lambda$, we have $\ell \leqslant q^{\gcd(m, R)}$. If in addition $m > n = \ell R$, then $m - n \geqslant \gcd(m, R) \geqslant \lceil\log_{q}\ell\rceil$.
\end{proposition}

\begin{proof}
Since $\dim_{\mathbb{F}_{q}} U = R = \deg_{q}(D - \lambda X)$, the root bound gives $U = \ker(D - \lambda X)$. Hence $D(\lambda x) = \lambda^{2}x$ holds on $U$ if and only if $\lambda U \subseteq U$, proving that~(1) and~(2) are equivalent. Under~(2), $U$ is closed under multiplication by $\mathbb{F}_{q}(\lambda)$, so $[\mathbb{F}_{q}(\lambda):\mathbb{F}_{q}]$ divides both $R$ and $m$. In particular $\lambda^{[R]} = \lambda$, so the $X^{[R]}$-term cancels in $D(\lambda X) - \lambda D(X)$; since this polynomial vanishes on $U$ and has $q$-degree less than $R$, it vanishes identically, showing that~(2) implies~(3). Evaluation gives~(1) from~(3). Thus every label lies in $\mathbb{F}_{q^{\gcd(m, R)}}$, bounding $\ell \leqslant q^{\gcd(m, R)}$, and any positive difference $m - n$ is divisible by $\gcd(m, R)$.
\end{proof}

\begin{corollary}\label{cor:scalar-gap}
Taking $q = 2$, $s \geqslant 4$, and $W = \mathbb{F}_{2}$ in Proposition~\ref{prop:commuting} yields $R = 2s$, $\ell = 2^{s - 1} - 1$, and $m = n + s$. Among extension degrees strictly greater than $n$, $n + s$ is the least degree admitting the scalar-iterate identities of Proposition~\ref{prop:scalar-gap} on these groups.
\end{corollary}

\begin{proof}
Proposition~\ref{prop:commuting} attains $m = n + s$. Any smaller positive gap $h = m - n < s$ would satisfy $\gcd(2s, h) \geqslant s - 1$ by Proposition~\ref{prop:scalar-gap}, forcing $h = s - 1$ and $s - 1 \mid 2s$, which is impossible for $s \geqslant 4$.
\end{proof}

\section{Parameters, shortening, and decoding}\label{sec:comparison}

\subsection{Comparison of sufficient conditions}

Table~\ref{tab:ranges} collects the sufficient conditions and admissible dimensions across all constructions over a prescribed field $\mathbb{F}_{q^{m}}$.

\begin{table}[!htbp]
\centering
\small
\caption{Sufficient conditions and information dimensions for $n = \ell R \leqslant m$.}\label{tab:ranges}
\begin{tabularx}{\linewidth}{@{}>{\raggedright\arraybackslash}p{0.20\linewidth}
                               >{\raggedright\arraybackslash}p{0.41\linewidth}
                               >{\raggedright\arraybackslash}X@{}}
\toprule
Construction & Hypotheses & Dimensions \\
\midrule
Subfield evaluation & $R \mid m$ with independent group scalars over $\mathbb{F}_{q^{R}}$ & All $r, k$ by Theorem~\ref{thm:subfield}. Construction~1 of~\cite{kadhe} assumes $n \mid m$ and $r \mid k$. \\
\addlinespace
Drinfeld torsion~\cite{bdm} & $\ell \leqslant q - 1$; a rank-$R$ module of characteristic coprime to the chosen product of linear factors, with the corresponding torsion in $\mathbb{F}_{q^{m}}$ & $k = (t + 1)r$ as in~\cite[Theorem~3.1]{bdm}. \\
\addlinespace
Projective interpolation & $\ell \leqslant q^{\gcd(m, R)} + 1$ & All $r, k$ on the same groups. For $\ell \leqslant q + 1$, every $m \geqslant n$. \\
\addlinespace
Polynomial residues & $\ell \geqslant 2$; coprime monic degree-$R$ denominators and \eqref{eq:residue-test} at $D = tR + u - 1 \geqslant r - 1$ & The selected $k$. At $t = 1$, Corollary~\ref{cor:leading} gives \eqref{eq:residue-count}. \\
\addlinespace
Semilinear operator & Lemma~\ref{lem:fixed} and $\ell \leqslant s$, for example $R$ a characteristic power and $R^{2} - 1 \mid m$, $\ell \leqslant R - 1$ & All $r, k$ on the same groups, including families with $\gcd(m, R) = 1$. \\
\addlinespace
Commuting operator & $Q = q^{s}$, $m = s(Q - 1)$, $R = sA$, $\ell \leqslant Q/A - 1$, with $A$ as in Proposition~\ref{prop:commuting} & All $r, k$, with a scalar iterate formula. The projective condition also holds. \\
\addlinespace
Duality & The rank-one test \eqref{eq:test} at $t$ on the given points & Dimensions $tr + u$ and $(\ell - 1 - t)r + u$ by Theorem~\ref{thm:duality}. \\
\addlinespace
Coefficient specialization & Presentations over $\mathbb{F}_{q^{g}}$, $g = \gcd(n, m)$, and $m > (n - g)\min(2k, d - 1)$ & The selected $k$, with either generators or checks by Theorem~\ref{thm:transfer}. \\
\addlinespace
Small and large $k$ & Every $m \geqslant n$ & $k \leqslant r$ or $(\ell - 1)r < k \leqslant \ell r$, by Proposition~\ref{prop:end-dimensions}. \\
\bottomrule
\end{tabularx}
\end{table}

At $(q, m, R, r) = (2, 22, 4, 3)$, Theorem~\ref{thm:projective} provides five projective labels, whereas at $k = 7$ ($t = 2$) the ceiling \eqref{eq:ceiling} in Theorem~\ref{thm:residue-ceiling} allows at most three residue groups. Conversely, at $m = 31$, $R = 6$, $r = 5$, and $k = 6$, Example~\ref{ex:residue} achieves five groups while Theorem~\ref{thm:projective} gives only three. Table~\ref{tab:parameters} summarizes the concrete binary examples.

\begin{table}[!htbp]
\centering
\small
\caption{Examples over prescribed binary extension fields.}\label{tab:parameters}
\begin{tabularx}{\linewidth}{@{}lccccX@{}}
\toprule
Construction & $m$ & $R$ & $r$ & $[n, k, d]$ & Parameter or structural feature \\
\midrule
Projective & $11$ & $3$ & $2$ & $[9, 3, 6]$ & Three groups at every $m \geqslant 9$. \\
Projective & $22$ & $4$ & $3$ & $[20, 7, 12]$ & Theorem~\ref{thm:residue-ceiling} gives at most three groups for residues. \\
Duality & $22$ & $4$ & $3$ & $[20, 11, 7]$ & Uses the rank-one test at $t = 1$ on the projective points. \\
Residue & $31$ & $6$ & $5$ & $[30, 6, 24]$ & Five denominators with the same two leading coefficients. \\
Semilinear & $63$ & $8$ & $4$ & $[56, 16, 29]$ & Seven groups with $\gcd(m, R) = 1$. \\
Commuting & $60$ & $8$ & $4$ & $[56, 16, 29]$ & Least possible $m > n$ for the iterates in Proposition~\ref{prop:scalar-gap}. \\
\bottomrule
\end{tabularx}
\end{table}

The final two rows of Table~\ref{tab:parameters} contrast the behavior of the second iterate. In degree $60$, the seven labels of Example~\ref{ex:operator-60} lie in $\mathbb{F}_{16}$ and satisfy $D^{2}(x) = \lambda_{v}^{2}x$ on every group. In degree $63$, $\gcd(63, 8) = 1$, so Proposition~\ref{prop:scalar-gap} permits at most two distinct labels for a scalar-iterate operator of $2$-degree $8$ (without restricting the number of scalars in \eqref{eq:ordinary}). In Example~\ref{ex:operator-63}, for $x = a_{v}b$ with $b \in U$ and $a_{v} \in \mathbb{F}_{2^{7}}^{\times}$, the map $a \mapsto a^{[8]}$ squares elements of $\mathbb{F}_{2^{7}}$, yielding
\[
 T(x) = a_{v} x, \qquad T^{2}(x) = a_{v}^{3} x
\]
rather than $a_{v}^{2}x$. At these parameters, projective interpolation supplies three labels and \cite[Theorem~3.1]{bdm} supplies only $\mathbb{F}_{2}^{\times}$. Field presentations, generator or check matrices, and words attaining $d$ for every row of Table~\ref{tab:parameters} are provided in the supplementary files.

\subsection{Shortening on repair groups}\label{subsec:short}

Let $\mathcal{C}$ be an optimal code of dimension $tr + u$. Shortening $\mathcal{C}$ on any $t$ groups preserves rank weight and leaves dimension at least $u$. Applying \eqref{eq:singleton} to length $n - tR$ and distance at least $n - tR - u + 1$ forces exact parameters $[n - tR, u, d]$. The converse does not hold. Repeating a nonzero local block across every group leaves its rank unchanged, yet shortening on any single group eliminates that codeword.

\Needspace{10\baselineskip}
\begin{theorem}\label{thm:short}
Let $1 \leqslant t < \ell$, let $g_{1}, \ldots, g_{\ell} \in \mathbb{F}_{q}[Z]$ be pairwise coprime monic polynomials of degree $R$, and let $\mathbb{F}_{q^{m}} = \mathbb{F}_{q}(\theta)$. Form \eqref{eq:ordinary} with
\begin{equation}\label{eq:short-pts}
 \eta_{v} = g_{v}(\theta), \qquad y_{vi} = \frac{\theta^{i}}{g_{v}(\theta)}
 \qquad (0 \leqslant i < R).
\end{equation}
The $n$ points \eqref{eq:short-pts} are linearly independent over $\mathbb{F}_{q}$, the code has dimension $k = tr + u$, every local code is an $[R, r, R - r + 1]$ Gabidulin code, and every shortening on $t$ repair groups is an $[(\ell - t)R, u, d]$ Gabidulin code. When $t \geqslant 2$, or when $t = 1$ and $u = r$, the global minimum rank distance is only $R - r + 1$.
\end{theorem}

\begin{proof}
Since $m > R$, the values $\eta_{v} = g_{v}(\theta)$ are nonzero and distinct. The points \eqref{eq:short-pts} agree with \eqref{eq:residue-generator}, so Lemma~\ref{lem:denominators} gives $\mathbb{F}_{q}$-independence. The argument after \eqref{eq:ordinary} gives dimension $k$. Since $t \geqslant 1$, the $j = 0$ rows generate the full $[R, r, R - r + 1]$ local Gabidulin code on every group.

At $j = 1$, \eqref{eq:short-pts} simplifies to
\begin{equation}\label{eq:short-rep}
 \eta_{v}y_{vi} = \theta^{i} \qquad (1 \leqslant v \leqslant \ell, \ 0 \leqslant i < R),
\end{equation}
which does not depend on $v$. If $t \geqslant 2$ or $(t, u) = (1, r)$, all $r$ rows with $j = 1$ belong to \eqref{eq:ordinary}. By \eqref{eq:short-rep}, their span consists of all words obtained by repeating a codeword of the $[R, r, R - r + 1]$ Gabidulin code on $1, \theta, \ldots, \theta^{R - 1}$ in every group. A minimum-weight local word repeated this way has global rank $R - r + 1$. By locality, no nonzero codeword can have smaller rank.

Fix a subset $S \subseteq \{1, \ldots, \ell\}$ of size $t$. On group $v$, any codeword evaluates at $y_{v0}, \ldots, y_{v, R - 1}$ a polynomial of the form
\begin{equation}\label{eq:short-poly}
 \sum_{h = 0}^{r - 1} \bigl(P_{h}(\eta_{v})X\bigr)^{[h]}.
\end{equation}
Applying $\sigma^{-h}$ to the message scalars lets $P_{h} \in \mathbb{F}_{q^{m}}[Y]$ vary independently, with $\deg P_{h} \leqslant t$ for $h < u$ and $\deg P_{h} < t$ for $h \geqslant u$. By Moore independence, \eqref{eq:short-poly} vanishes on group $v$ if and only if $P_{h}(\eta_{v}) = 0$ for every $h$. Put
\begin{equation}\label{eq:short-ds}
 D_{S}(Y) = \prod_{i \in S}(Y - \eta_{i}).
\end{equation}
Vanishing on $S$ holds precisely when $P_{h} = c_{h}D_{S}$ ($c_{h} \in \mathbb{F}_{q^{m}}$) for $h < u$ and $P_{h} = 0$ for $h \geqslant u$. By \eqref{eq:short-ds}, the shortened code is generated by the first $u$ Moore rows on $D_{S}(\eta_{v})y_{vi}$ ($v \notin S$).

Set $h_{v}(Z) = \prod_{i \in S}(g_{v}(Z) - g_{i}(Z))$ for $v \notin S$, so that $D_{S}(\eta_{v}) = h_{v}(\theta)$. Each $h_{v}$ is a unit modulo $g_{v}$ since $g_{v} - g_{i} \equiv -g_{i} \pmod{g_{v}}$, and monicity gives $\deg h_{v} \leqslant t(R - 1)$. Clearing the $\ell - t$ denominators in an $\mathbb{F}_{q}$-linear relation among the points $h_{v}(\theta)\theta^{i}/g_{v}(\theta)$ gives a polynomial of degree at most
\begin{equation}\label{eq:short-deg}
 (R - 1) + t(R - 1) + (\ell - t - 1)R = n - t - 1 < m.
\end{equation}
By \eqref{eq:short-deg} and Lemma~\ref{lem:denominators}, these points are $\mathbb{F}_{q}$-independent. The shortened code is therefore an $[(\ell - t)R, u, d]$ Gabidulin code.
\end{proof}

\begin{example}\label{ex:short}
Over $\mathbb{F}_{2^{29}}$ with $\theta^{29} + \theta^{2} + 1 = 0$, take $\ell = 6$, $R = 4$, $r = 2$, and $k = 6$. Use the six pairwise coprime denominators
\[
 \begin{gathered}
 Z^{4}, \qquad (Z + 1)^{4}, \qquad (Z^{2} + Z + 1)^{2}, \\
 Z^{4} + Z + 1, \qquad Z^{4} + Z^{3} + 1, \qquad Z^{4} + Z^{3} + Z^{2} + Z + 1.
 \end{gathered}
\]
All $15$ shortenings on two groups are $[16, 2, 15]$ Gabidulin codes. The repeated word coming from $X^{2} + X$ has rank weight $3$, so the global minimum rank distance is $3$ instead of $d = 15$.
\end{example}

The first criterion in Lemma~\ref{lem:rank-tests} detects this drop directly. Let $e_{vi}$ be the standard basis vector at coordinate $i$ of group $v$. The repeated word $c$ of Example~\ref{ex:short} satisfies
\begin{equation}\label{eq:short-diff-ann}
 c(e_{vi} - e_{1i}) = 0 \qquad (2 \leqslant v \leqslant 6, \ 0 \leqslant i < 4).
\end{equation}
Discarding the first group shows that these $20$ differences are independent over $\mathbb{F}_{2}$. Put any $n - d + 1 = 10$ columns from \eqref{eq:short-diff-ann} into a matrix $A$. Writing $c = zG$ gives $zGA = 0$ with $z \neq 0$, so $\operatorname{rank}_{\mathbb{F}_{2^{29}}}(GA) < k$. Each column of $A$ couples two groups. By contrast, the global degree bound in our evaluation codes controls the kernel over the entire span of the evaluation points.

\subsection{Unique decoding using the ambient Gabidulin code}

Set $D = tR + u - 1$. Every direct evaluation code in Sections~\ref{sec:projective}--\ref{sec:semi} is a subcode of $\operatorname{ev}(\mathcal{L}_{D})$ with the same minimum rank distance $n - D$. Decoding inside the ambient Gabidulin code corrects up to $w = \lfloor(n - D - 1)/2\rfloor$ rank errors.

Given received values $y_{i} = f(x_{i}) + e_{i}$ with $\operatorname{wt}_{R}(e) \leqslant w$, Loidreau's decoder~\cite{loidreau} solves
\begin{equation}\label{eq:loidreau-p1}
 N(x_{i}) = V(y_{i}) \quad (1 \leqslant i \leqslant n), \qquad
 \deg_{q} N \leqslant D + w, \quad \deg_{q} V \leqslant w
\end{equation}
for a nonzero pair $(N, V)$ of linearized polynomials. Setting $V = A_{\operatorname{span}_{\mathbb{F}_{q}}\{e_{1}, \ldots, e_{n}\}}$ and $N = V \circ f$ proves that a nonzero solution exists. In any nonzero solution of \eqref{eq:loidreau-p1}, we must have $V \neq 0$ since $n > D + w$. Extend $x_{i} \mapsto e_{i}$ $\mathbb{F}_{q}$-linearly to $\operatorname{span}_{\mathbb{F}_{q}}\{x_{1}, \ldots, x_{n}\}$. Its kernel has dimension at least $n - w > D + w$, and $N - V \circ f$ vanishes on this kernel. By the root bound,
\begin{equation}\label{eq:loidreau-factor}
 N = V \circ f.
\end{equation}
Left division recovers $f$ from \eqref{eq:loidreau-factor}. If $vX^{[h]}$ and $cX^{[j]}$ are the leading terms of $V$ and the current remainder of $N$, the next term of $f$ is $(c/v)^{[-h]} X^{[j - h]}$. Subtracting its composition with $V$ until zero remainder takes $O(n^{3})$ field and Frobenius operations together with solving \eqref{eq:loidreau-p1}.

For the dual family of Theorem~\ref{thm:duality}, set $i = n - d + 1$ and pick $0 \neq y \in M_{n - 1}^{\perp}$. By MRD duality, $\operatorname{wt}_{R}(y) = n$. For $0 \leqslant h < i$ and $0 \leqslant j < n - i$, we have $j + h \leqslant n - 2$ and
\begin{equation}\label{eq:dual-dec-orth}
 \bigl\langle y^{[-h]}, \boldsymbol{x}^{[j]}\bigr\rangle^{[h]}
 = \bigl\langle y, \boldsymbol{x}^{[j + h]}\bigr\rangle = 0.
\end{equation}
By \eqref{eq:dual-dec-orth}, the $i$ rows $y^{[-h]}$ ($0 \leqslant h < i$) span $M_{n - i}^{\perp}$. In reverse order they are the first $i$ Moore rows on $y^{[-(i - 1)]}$, so the same decoder \eqref{eq:loidreau-p1} applies at $D = i - 1$.

\section{Conclusion and further work}\label{sec:conclusion}

Fix $\mathbb{F}_{q}$-independent evaluation points in $\mathbb{F}_{q^{m}}$. Inside $\operatorname{ev}(\mathcal{L}_{tR + r - 1})$, shortening on $t$ groups determines the only possible subcode of dimension $(t + 1)r$, and \eqref{eq:test} decides whether its local projections have dimension at most $r$. Outside this ambient Gabidulin code, optimal shortenings on every $t$ groups do not force global optimality. In Example~\ref{ex:short}, all $15$ shortenings on two groups have distance $15$, whereas the global distance is $3$.

For $\ell \leqslant q + 1$, Theorem~\ref{thm:projective} gives deterministic optimal codes at every $m \geqslant n$ and every admissible dimension. For larger $\ell$, Theorem~\ref{thm:semi} produces infinite families with $\gcd(m, R) = 1$. It remains open how far the divisibility hypotheses of Theorem~\ref{thm:semi} can be weakened while keeping all dimensions, especially intermediate dimensions at small $m - n$ for fixed $q, R, r$.

More generally, shortening on $t$ groups also leaves dimension $r$ inside an arbitrary $[n, tR + r]$ MRD code; characterizing when the resulting local restrictions align via invariant subspaces, and determining when distinct choices yield semilinearly equivalent codes, merits further study. Finally, Theorem~\ref{thm:residue-ceiling} bounds $\ell$ under a polynomial-residue hypothesis, and establishing parameter bounds independent of the choice of interpolation polynomials remains an open problem.

\section*{Acknowledgments}
The author thanks Junjie Huang for proposing a probabilistic interpolation approach to optimal codes with rank locality, which motivated the study of deterministic constructions over prescribed extension fields, and Chuangqiang Hu of Sun Yat-sen University for academic guidance and valuable discussions.

\section*{Statements and Declarations}
\noindent\textbf{Competing interests.}
The author declares no competing financial or non-financial interests.

\smallskip\noindent\textbf{Data and code availability.}
The supplementary reproducibility files contain Python~3 code, finite-field presentations, generator and parity-check matrices, and computational certificates for the numerical examples.

\smallskip\noindent\textbf{Lean formalization.}
A Lean~4 formalization snapshot covering a substantial part of the algebraic and coding-theoretic results of this paper and its companion, the connection between the constructed systematic parity-check map and the decoder, and explicit operation-count bounds for the direct and systematic decoders is included in the ancillary files under \texttt{anc/lean/}. It is not an end-to-end formalization of every algorithm and running-time assertion; the remaining gaps are documented in the included verification report. The snapshot was built from source in a fresh directory, and its axiom audit reports only the standard axioms.

\smallskip\noindent\textbf{Use of generative AI.}
Generative AI tools (ChatGPT/Codex and Gemini) assisted with exploring and checking arguments, drafting and revision, and supporting finite-field computations and bibliographic checks. Generative AI tools also assisted in developing the Lean~4 formalization snapshot included in the ancillary files. The author takes full responsibility for all mathematical claims, computations, citations, and the final text.


\begin{thebibliography}{11}
\bibitem{abnr}
G.~N. Alfarano, M.~Borello, A.~Neri, and A.~Ravagnani,
Linear cutting blocking sets and minimal codes in the rank metric,
\emph{J. Combin. Theory Ser. A} \textbf{192} (2022), 105658.
\href{https://doi.org/10.1016/j.jcta.2022.105658}{doi:10.1016/j.jcta.2022.105658}

\bibitem{bdm}
L.~Bastioni, M.~O. Darwish, and G.~Micheli,
Optimal rank-metric codes with rank-locality from Drinfeld modules,
\emph{SIAM J. Appl. Algebra Geom.} \textbf{10} (2026), 467--489.
\href{https://doi.org/10.1137/25M1777852}{doi:10.1137/25M1777852}

\bibitem{berger}
T.~P. Berger,
Isometries for rank distance and permutation group of Gabidulin codes,
\emph{IEEE Trans. Inform. Theory} \textbf{49} (2003), 3016--3019.
\href{https://doi.org/10.1109/TIT.2003.819322}{doi:10.1109/TIT.2003.819322}

\bibitem{ep}
M.~Euler and C.~Petit,
New results on quasi-subfield polynomials,
\emph{Finite Fields Appl.} \textbf{75} (2021), 101881.
\href{https://doi.org/10.1016/j.ffa.2021.101881}{doi:10.1016/j.ffa.2021.101881}

\bibitem{gab}
E.~M. Gabidulin,
Theory of codes with maximum rank distance,
\emph{Probl. Inf. Transm.} \textbf{21} (1985), 1--12.
\href{https://www.mathnet.ru/eng/ppi967}{Math-Net.Ru record}

\bibitem{glnz}
C.~Garnier, J.~Lavauzelle, J.~Nardi, and I.~Zappatore,
New perspectives for code locality in the rank metric,
preprint, \href{https://arxiv.org/abs/2607.24295}{arXiv:2607.24295} (2026).

\bibitem{hm}
A.-L. Horlemann-Trautmann and K.~Marshall,
New criteria for MRD and Gabidulin codes and some rank-metric code constructions,
\emph{Adv. Math. Commun.} \textbf{11} (2017), 533--548.
\href{https://doi.org/10.3934/amc.2017042}{doi:10.3934/amc.2017042}

\bibitem{kadhe}
S.~Kadhe, S.~El~Rouayheb, I.~Duursma, and A.~Sprintson,
Codes with locality in the rank and subspace metrics,
\emph{IEEE Trans. Inform. Theory} \textbf{65} (2019), 5454--5468.
\href{https://doi.org/10.1109/TIT.2019.2915539}{doi:10.1109/TIT.2019.2915539}

\bibitem{loidreau}
P.~Loidreau,
A Welch--Berlekamp like algorithm for decoding Gabidulin codes,
in \emph{Coding and Cryptography}, Lecture Notes in Comput. Sci., vol.~3969,
Springer, Berlin (2006), pp.~36--45.
\href{https://doi.org/10.1007/11779360_4}{doi:10.1007/11779360\_4}

\bibitem{pr}
R.~Pratihar and T.~H. Randrianarisoa,
Constructions of optimal rank-metric codes from automorphisms of rational function fields,
\emph{Adv. Math. Commun.} \textbf{17} (2023), 262--287.
\href{https://doi.org/10.3934/amc.2022034}{doi:10.3934/amc.2022034}

\bibitem{sz}
P.~Santonastaso and F.~Zullo,
Linearized trinomials with maximum kernel,
\emph{J. Pure Appl. Algebra} \textbf{226} (2022), 106842.
\href{https://doi.org/10.1016/j.jpaa.2021.106842}{doi:10.1016/j.jpaa.2021.106842}
\end{thebibliography}
\end{document}